\documentclass{aa}  
\usepackage{graphicx}
\usepackage{txfonts}
\usepackage{lipsum}
\usepackage{subcaption}
\usepackage{lscape}
\usepackage{placeins}
\usepackage{url}
\usepackage{xcolor}

\begin{document}
  \title{SN\,2025ztn: A rapidly rising type~IIb supernova with a low ejecta mass}

\titlerunning{SN\,2025ztn}

  \author{
  Xinjie Luo\inst{1,2,3}
  \and Luhan Li\inst{1,2,3}
  \and Jianguo Wang\inst{1,2,3}
  \and Yufeng Fan\inst{1,2,3}
  \and Dengkai Jiang\inst{1,2,3}
  \and Bo Wang\inst{1,2,3}
  }

  \institute{
  Yunnan Observatories, Chinese Academy of Sciences, Kunming 650216, China;
  \and
  International Centre of Supernovae, Yunnan Key Laboratory, Kunming 650216, China
  \and
  University of Chinese Academy of Sciences, Beijing 100049, China
  }

\abstract{
Stripped-envelope supernovae (SNe) provide important probes of the mass-loss histories of massive stars before core collapse.
We present optical photometric and spectroscopic observations of SN\,2025ztn, a type IIb supernova (SN\,IIb) discovered shortly after explosion in the galaxy UGCA~023, with temporal coverage extending to $\sim$120~days after explosion.
No distinct optical shock-cooling component is identified in the available early-time data.
The $g$-band light curve exhibits a rapid rise, reaching a peak absolute magnitude of about -17.58~mag in $14.72\pm1.61$~days.
This rise time is substantially shorter than the optical rise times of approximately 20~days commonly observed in many well-studied SNe\,IIb. 
Based on the optical pseudo-bolometric light curve constructed from the multi-band photometry, SN\,2025ztn reached a peak luminosity of $L_{\rm peak}=(1.67\pm0.19)\times10^{42}\,\rm {erg\,s^{-1}}$.
An Arnett-like fit to the blackbody-corrected bolometric light curve yields a synthesised $^{56}{\rm Ni}$ mass of $M_{\rm Ni}=0.14\pm0.01\,M_\odot$, an ejecta mass of $M_{\rm ej}=1.4\pm0.3\,M_\odot$, and a kinetic energy of $E_{\rm K}=(0.4\pm0.1)\times10^{51}\,$erg.
These results place SN\,2025ztn among the low-ejecta-mass and low-energy members of the SN\,IIb population.
The spectra show an early transition from hydrogen-dominated to helium-dominated features, broadly similar to the evolution seen in the prototypical SN\,2008ax and the well-studied SN\,2020acat.
The oxygen mass and the [O~\textsc{i}]/[Ca~\textsc{ii}] flux ratio suggest an initial zero-age main-sequence mass of approximately $15$--$18~M_\odot$.
The combination of a rapid blue-band rise, low ejecta mass, and well-sampled early spectral evolution makes SN\,2025ztn a useful reference object for connecting the early photometric timescales of SNe\,IIb with the structure of their strongly stripped progenitors.
}


\maketitle
\nolinenumbers
\begingroup
\renewcommand{\thefootnote}{\fnsymbol{footnote}}
\footnotetext[1]{\raggedright
  Corresponding authors:
  \texttt{wangjg@ynao.ac.cn};
  \texttt{fanyf@ynao.ac.cn};
  \texttt{wangbo@ynao.ac.cn}}
\endgroup

\section{Introduction}

Core-collapse supernovae (CC-SNe) are among the most common types of supernovae in the observable Universe \citep{2011MNRAS.412.1419L,2011MNRAS.412.1441L}. 
Their observational diversity is largely determined by the structure of the progenitor at the time of explosion, especially by how much of the outer H- and He-rich envelope is retained \citep{filippenko1997optical,2014AJ....147...99M,valenti2016diversity}. 
Hydrogen-rich SNe\,II are produced by progenitors that explode with a substantial H-rich envelope and therefore show prominent hydrogen features in their spectra. 
Stripped-envelope supernovae (SE-SNe) arise from progenitors whose outer hydrogen and/or helium envelopes have been stripped to varying degrees before core collapse. 
SNe\,IIb retain low-mass hydrogen-rich envelopes, with residual hydrogen masses typically of order $10^{-2}$--$10^{-1}~M_\odot$ \citep{dessart2011core,hachinger2012much,2022MNRAS.511..691G}. 
SNe\,Ib have lost nearly all of their hydrogen-rich envelopes while retaining helium-rich layers, whereas SNe\,Ic are associated with more extensive stripping of both hydrogen and helium \citep{filippenko1997optical,2014AJ....147...99M}. 
SNe\,IIb initially show hydrogen features before evolving towards helium-dominated spectra \citep{1993ApJ...415L.103F}, making them useful probes of envelope-stripping mechanisms.

The physical mechanism for envelope stripping remains a matter of debate and is generally thought to proceed through two main channels. In the single star scenario, massive stars can lose mass through strong stellar winds during the Wolf--Rayet phase \citep{2007ARA&A..45..177C,2014ARA&A..52..487S}. 
In binary systems, the progenitor may lose its outer envelope via interaction with a companion star, such as mass transfer or common-envelope evolution. 
Although the single star channel can in principle lead to substantial envelope stripping under conditions of high initial mass and metallicity, numerous studies have suggested that wind-driven mass loss alone is insufficient to reproduce the observed rate of SE-SNe \citep{2011MNRAS.412.1522S}. 
In contrast, binary evolution models are capable of producing SE-SNe over a broader range of progenitor masses \citep{2017ApJ...840...10Y}, and observations indicate that a large fraction of massive stars are expected to undergo binary interaction \citep{2025ApJ...987L..10N}. 
Together, these lines of evidence increasingly point to binary interaction as the dominant physical pathway for the formation of most SE-SNe.

Early observational evidence for SNe\,IIb was provided by SN\,1987K, which underwent a clear spectral transition from a hydrogen-dominated SN\,II to a helium-dominated SN\,Ib \citep{1988AJ.....96.1941F}. 
SN\,1993J subsequently became the prototypical SN\,IIb, showing well-sampled spectral evolution, a double-peaked optical light curve, and strong evidence for a partially stripped progenitor in a binary system \citep{1993ApJ...415L.103F,1993Natur.364..509P,1993IAUC.5731....1R}. 
Since then, observations have shown that SNe\,IIb exhibit substantial diversity in their early light-curve behaviour. 
Some events, such as SN\,1993J, SN\,2011dh and SN\,2016gkg, display a prominent double-peaked optical light curve, in which the first peak is generally attributed to shock-cooling emission from an extended, low-mass H-rich envelope, while the second peak is powered mainly by the radioactive decay of $^{56}{\rm Ni}$ \citep{2012ApJ...757...31B,2013MNRAS.433....2S,2014ApJ...788..193N,2015A&A...580A.142E,2018Natur.554..497B}. 
In contrast, events such as SN\,2008ax and SN\,2020acat show a single-peaked light curve or a much less prominent early cooling component, suggesting more compact progenitors or more strongly stripped envelopes \citep{2008MNRAS.389..955P,2022MNRAS.513.5540M}. 
This diversity indicates that SNe\,IIb arise from progenitors spanning a range of residual H-envelope masses and radial extents. 
Early-time photometry is therefore crucial for probing the size and structure of the remaining envelope, while spectroscopy provides complementary constraints through the persistence of H$\alpha$, the strengthening of He~\textsc{i}, the velocity ordering of H, He, and metal lines, and the late-time [O~\textsc{i}] and [Ca~\textsc{ii}] emission. 
Well-sampled observations of SNe\,IIb beginning shortly after explosion are therefore essential for linking their early photometric evolution to the extent of envelope stripping, the ejecta structure, and the properties of their progenitors.

The rise time to the main radioactively powered peak provides an important observational proxy for the effective photon-diffusion timescale through the ejecta. 
In simple diffusion models, this timescale depends primarily on the ejecta mass, expansion velocity, and effective optical opacity, such that a shorter rise generally indicates a lower ejecta mass for comparable velocities and opacities \citep{1982ApJ...253..785A,2016MNRAS.457..328L}. 
However, the observed rise time can also be affected by the spatial distribution and mixing of $^{56}{\rm Ni}$, as well as by the wavelength-dependent temperature evolution of the ejecta \citep{2019ApJ...878...56K}. 
Multi-band rise times, combined with spectroscopic velocity measurements, therefore provide useful constraints on the ejecta mass and explosion energetics.

In this paper, we present optical photometric and spectroscopic observations of SN\,2025ztn, a rapidly rising SN\,IIb discovered shortly after explosion in UGCA~023. The photometric and spectroscopic observations, together with the data-reduction procedures, are described in Section~\ref{data acquisition}. The basic properties of SN\,2025ztn, including its explosion epoch, distance, and reddening, are presented in Section~\ref{basic target information}. We analyse the photometric evolution and bolometric properties in Section~\ref{photometry}, followed by the spectral evolution, line profiles, and velocity measurements in Section~\ref{spectroscopy}. Section~\ref{discussion} discusses the physical implications of our results, and the main conclusions are summarised in Section~\ref{conclusion}. Supplementary figures and observational data tables are presented in Appendices~\ref{appendix A} and \ref{appendix B}, respectively.

\section{Data acquisition}
\label{data acquisition}

\subsection{Photometry}

The optical photometry of SN\,2025ztn was primarily obtained with the Yunnan Faint Object Spectrograph and Camera (YFOSC) mounted on the Lijiang 2.4-m Telescope (LJT; \citealt{fan2015rapid,wang2019lijiang}). 
All images were processed following standard IRAF procedures, including bias subtraction, flat-field correction, and cosmic-ray removal. 
To minimise contamination from the host galaxy, template subtraction was performed using the \textsc{sfft} package \citep{2022ApJ...936..157H}. 
We adopted archival Pan-STARRS survey images as templates for the $griz$ bands. Since Pan-STARRS does not include a $u$-band, an archival SDSS $u$-band image was used instead.
Point-spread-function (PSF) fitting photometry \citep{1987PASP...99..191S} was then carried out to derive instrumental magnitudes. 
The instrumental magnitudes were calibrated using local comparison stars from the SDSS catalogue, which are listed in Table~\ref{tab:refstars}.
In addition, we incorporated publicly available data from the Zwicky Transient Facility (ZTF; \citealt{bellm2018zwicky, graham2019zwicky, dekany2020zwicky}) survey ($g$-band and $r$-band) and the Asteroid Terrestrial-impact Last Alert System (ATLAS; \citealt{2018PASP..130f4505T}) survey ($c$-band and $o$-band) to improve the temporal coverage of the light curves. 

Both the ZTF and ATLAS data were measured on difference images produced by their respective pipelines, with the host-galaxy contribution subtracted using the corresponding survey reference images.
Inspection of the ZTF difference images revealed significant subtraction residuals associated with several discrepant measurements (Fig.~\ref{fig:anomalous}).
The unusually faint $g$- and $r$-band measurements at approximately +11~days and the isolated bright $r$-band measurement at approximately +98~days coincide with negative and positive residuals, respectively.
We therefore attribute these deviations primarily to image-subtraction or PSF-photometry systematics rather than intrinsic variability.
All photometric measurements were corrected for Milky Way extinction. The log of the LJT photometric observations in the Sloan $ugriz$ bands is provided in Table~\ref{tab:photlog}.

\subsection{Spectroscopy}

The spectroscopic observations of SN\,2025ztn were primarily obtained with the LJT. 
All spectra obtained with LJT were reduced following standard procedures within the IRAF environment, including bias subtraction, flat-field correction, cosmic-ray removal, one-dimensional spectral extraction, wavelength calibration with comparison-lamp spectra, and flux calibration based on observations of spectrophotometric standard stars taken at similar airmasses. 
Telluric absorption features were corrected using standard-star spectra, and atmospheric extinction corrections were applied using local extinction data.

Additional spectra were obtained with the Liverpool Telescope (LT) equipped with SPRAT, the Multiple Mirror Telescope (MMT) equipped with Binospec, and the Fred Lawrence Whipple Observatory 1.5 m telescope (FLWO-1.5m) equipped with FAST. 
These spectra were retrieved from the Transient Name Server (TNS) as reduced one-dimensional products prepared by the reporting teams, with spectral extraction and wavelength and flux calibration already performed. We used the spectra as provided, applying only a rest-frame wavelength correction using the adopted host-galaxy redshift.
A detailed log of LJT spectroscopic observations, including the observing dates, instruments, and exposure times, is provided in Table~\ref{tab:speclog}.

\section{Basic target information}
\label{basic target information}

\subsection{Location and explosion epoch}

\begin{figure}
    \resizebox{\hsize}{!}{\includegraphics{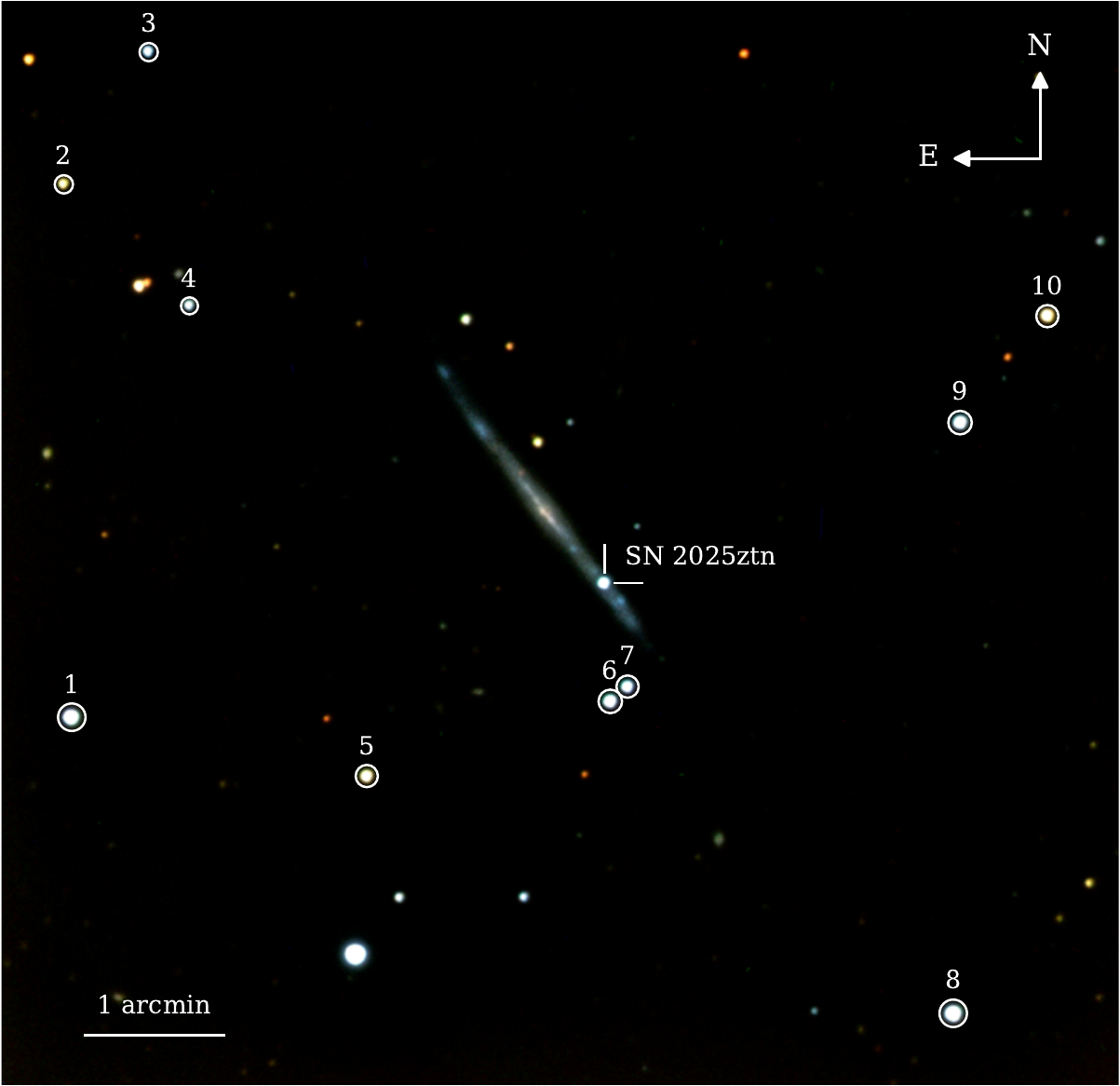}}
    \caption{Colour-composite $gri$ image of SN\,2025ztn in UGCA~023 obtained with the Lijiang 2.4 m telescope. North is up and east is to the left. The position of SN\,2025ztn is marked by the white crosshairs, and the circles indicate the standard stars used in this work.}
    \label{rgb}
\end{figure}

\begin{table}
\caption{Summary of the basic properties of SN\,2025ztn.}
\label{tab:basic}
\centering
\begin{tabular}{ll}
\hline\hline
Item & Value \\
\hline
RA (J2000)                 & $02^{\rm h}03^{\rm m}00.504^{\rm s}$ \\
Dec (J2000)                & $-09^{\circ}39^{\prime}50.05^{\prime\prime}$ \\
Redshift $z$               & $0.0123$ \\
Host galaxy                & UGCA~023 \\
Distance                   & $55.15 \pm 3.86~\rm Mpc$\\
Distance modulus           & $33.71 \pm 0.15~\rm mag$\\
$E(B-V)_{\rm MW}$          & $0.023~\rm mag$\\
$E(B-V)_{\rm host}$        & $0.085 \pm 0.016~\rm mag$\\
Last non-detection (MJD)   & $60959.05$ \\
First detection (MJD)      & $60959.33$ \\
Adopted explosion epoch (MJD) & $60959.19 \pm 0.14$\\
\hline
\end{tabular}
\end{table}

SN\,2025ztn (ZTF25abwjtwc) was discovered by the ZTF on 2025 October 11.33 UT (corresponding to MJD~60959.33; all calendar dates are given in UT), at an $r$-band magnitude of 19.18~mag \citep{2025TNSTR4074....1R}.
Its J2000 coordinates are $\mathrm{RA}=02^{\rm h}03^{\rm m}00.504^{\rm s}$ and $\mathrm{Dec}=-09^{\circ}39^{\prime}50.05^{\prime\prime}$. SN\,2025ztn is located in UGCA~023, approximately $27.5^{\prime\prime}$ south and $22.9^{\prime\prime}$ west of the galaxy centre (see Figure~\ref{rgb}). 
The NASA/IPAC Extragalactic Database (NED; \citealt{1991ASSL..171...89H}) indicates that UGCA~023 is an Sd galaxy viewed nearly edge-on \citep{1991rc3..book.....D}.
Adopting a standard cosmology with $H_0 = 67.8 \pm 4.7~{\rm km~s^{-1}~Mpc^{-1}}$, $\Omega_{\rm M}=0.31$, $\Omega_{\Lambda}=0.69$ \citep{2005ApJS..160..149S}, and applying flow corrections for Virgo infall, the Great Attractor, and the Shapley supercluster, we obtain a Hubble-flow distance of $d = 55.15 \pm 3.86$ Mpc, corresponding to a distance modulus of $\mu = 33.71 \pm 0.15$ mag. 

Shortly after discovery, SN\,2025ztn was classified as a SN\,IIb based on its early-time spectroscopic properties \citep{2025TNSCR4093....1W}. 
The TNS classification report gives a redshift of $z=0.0123$, measured from narrow emission lines of the host galaxy \citep{2025TNSCR4810....1D}. 
The early ZTF and ATLAS observations provide a tight constraint on the explosion epoch. 
The last non-detection was reported by ATLAS on MJD~60959.05 (UT~2025 October~11.05) in the wide-ATLAS filter band, with a limiting magnitude of 19.31. 
The first ZTF detection occurred 0.28~days later, on MJD~60959.33. Taking the midpoint of these two epochs and half of their separation as the uncertainty, we adopt MJD~$60959.19 \pm 0.14$ as the explosion epoch throughout this paper.

\subsection{Reddening}
\label{reddening}
\begin{figure}
    \resizebox{\hsize}{!}{\includegraphics{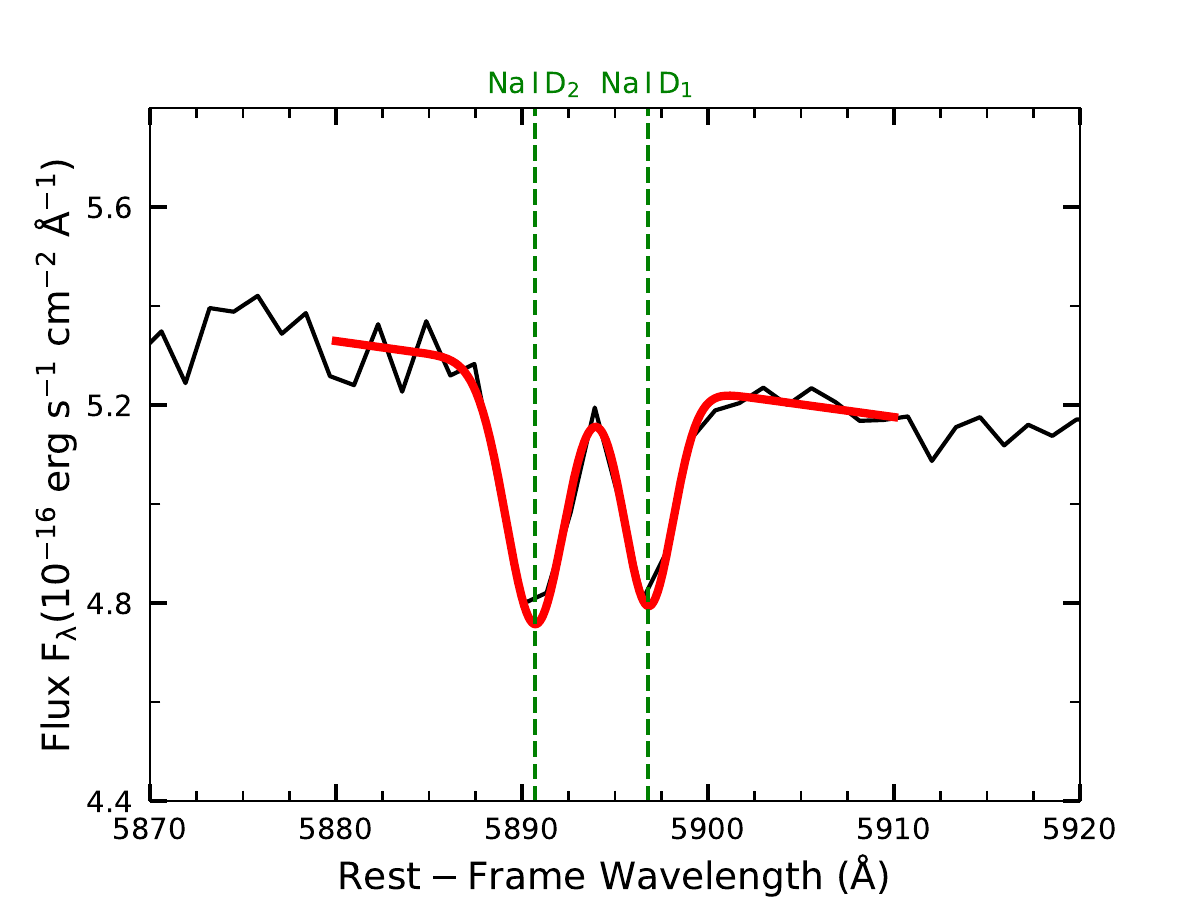}}
    \caption{Na~\textsc{i}~D absorption region in the rest--frame spectrum of SN\,2025ztn obtained on 2025 October 18 with MMT/Binospec. The black curve shows the observed spectrum, while the red curve represents the best--fit model consisting of a linear continuum and two Gaussian absorption components corresponding to the Na~\textsc{i} D$_2$ (5889.95~\AA) and D$_1$ (5895.92~\AA) lines.}
    \label{Na_I_D}
\end{figure}

We retrieved the Milky Way (MW) foreground reddening towards SN\,2025ztn from the NED, obtaining $E(B-V)_{\rm MW}=0.023~{\rm mag}$ based on the dust-extinction map of \citet{2011ApJ...737..103S}. 
The total line-of-sight reddening consists of the foreground contribution from the MW and the internal extinction within the host galaxy. 
The equivalent width (EW) of the Na~\textsc{i}~D absorption features has been widely used as an empirical tracer of interstellar dust reddening. 
We therefore use the MMT/Binospec spectrum obtained on 2025 October 18 to measure the Na~\textsc{i}~D EWs and constrain the host-galaxy reddening.

We fitted the Na~\textsc{i}~D absorption features with a linear continuum and two Gaussian components, obtaining EWs of $0.38~\AA$ and $0.28~\AA$ for the Na~\textsc{i}~$\rm {D_2}$ and Na~\textsc{i}~$\rm {D_1}$ lines, respectively. \citet{2012MNRAS.426.1465P} derived empirical relations between the Na~\textsc{i}~D EW and interstellar reddening. The relation for the $\rm {D_2}$ component is
\begin{equation}
\log_{10} E(B-V) = 2.16~{\rm EW}({\rm D}_2)-1.91 \pm 0.15,
\end{equation}
while that for the D$_1$ component is
\begin{equation}
\log_{10} E(B-V) = 2.47~{\rm EW}({\rm D}_1)-1.76 \pm 0.17.
\end{equation}
For the combined equivalent width of both components, the relation is
\begin{equation}
\log_{10} E(B-V) =
1.17~{\rm EW}({\rm D}_1+{\rm D}_2)-1.85 \pm 0.08.
\end{equation}

Although the Na~\textsc{i}~D EW--reddening relation exhibits considerable intrinsic scatter, the relatively weak absorption detected towards SN\,2025ztn indicates only modest host-galaxy extinction. 
Since both components are resolved and the calibration based on their combined EW has the smallest quoted scatter, we adopt the value derived from the total EW, $E(B-V)_{\rm host}=0.085\pm0.016~{\rm mag}$, as our estimate of the host-galaxy reddening. 
The presence of modest host extinction is also plausible given the nearly edge-on orientation of UGCA~023.
The resulting total line-of-sight reddening is therefore $E(B-V)_{\rm total}=0.108\pm0.016~{\rm mag}$, which is adopted throughout the following analysis.

\section{Photometry}
\label{photometry}

\subsection{Apparent magnitude light curves}

\begin{figure}
    \resizebox{\hsize}{!}{\includegraphics{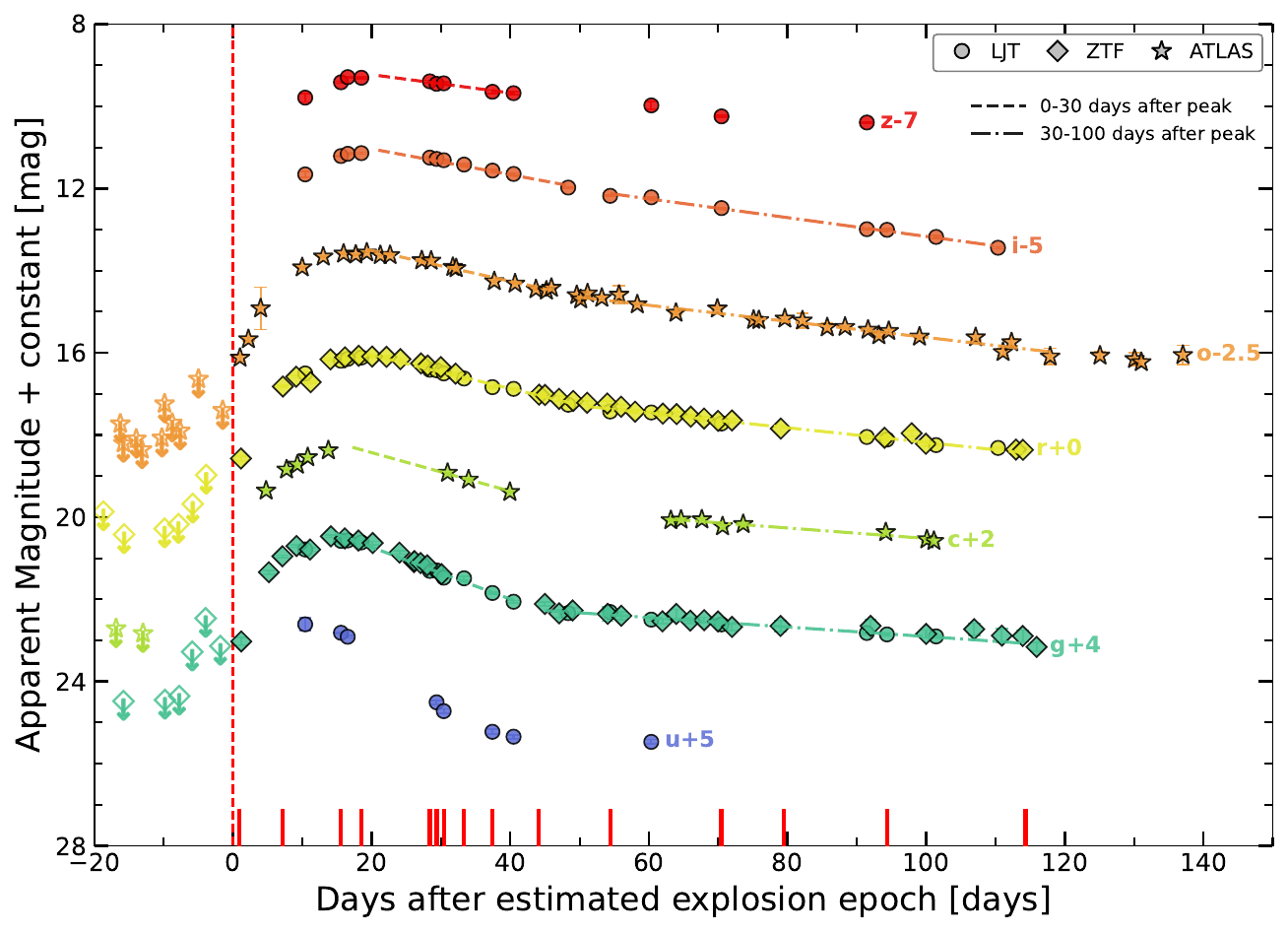}}
    \caption{Multi-band (Sloan $ugriz$ and ATLAS $co$) light curves of SN\,2025ztn. The data points are vertically offset for clarity. Different colours represent different filters, while symbols of the same colour but different shapes indicate observations obtained with different telescopes. The red dashed line at epoch 0 marks the adopted explosion epoch (MJD = 60959.19), and the epochs of the spectroscopic observations are indicated by vertical red solid lines at the bottom of the figure. The coloured dashed and dash-dotted lines represent the linear fits to the light-curve decline over 0--30 and 30--100 days after maximum light in each band, respectively. Downward arrows denote upper limits. All photometric measurements include error bars, which are typically smaller than the symbol sizes.}
    \label{fig:lightcurves}
\end{figure}

\begin{table*} 
\centering
\caption{Apparent light curve parameters of SN\,2025ztn.}
\label{tab:lightcurves}
\begin{tabular}{cccccccc}
\hline
Filter & First observation epoch & $t_{\rm peak}$ & $t_{\rm rise}$ & $m_{\rm peak}$ & $\gamma_{0-30}$ & $\gamma_{30-100}$ & $\gamma_{0-100}$ \\
       & (MJD)                   & (MJD)          & (days)         & (mag)          & (mag/100days)      & (mag/100~days)        & (mag/100~days) \\
\hline
$g$ & 60960.38 & $60973.91 \pm 1.61$ & 14.72 & $16.49 \pm 0.07$ & $6.31 \pm 0.19$ & $1.16 \pm 0.07$ & $3.04 \pm 0.19$ \\
$c$ & 60963.97 & $60976.43 \pm 1.64$ & 17.24 & $16.31 \pm 0.01$ & $4.69 \pm 0.13$ & $1.27 \pm 0.15$ & $3.12 \pm 0.24$ \\
$r$ & 60960.34 & $60978.49 \pm 1.59$ & 19.30 & $16.09 \pm 0.02$ & $4.05 \pm 0.12$ & $1.79 \pm 0.05$ & $2.59 \pm 0.08$ \\
$o$ & 60960.21 & $60978.60 \pm 1.15$ & 19.41 & $16.07 \pm 0.02$ & $3.74 \pm 0.19$ & $1.96 \pm 0.07$ & $2.85 \pm 0.10$ \\
$i$ & 60969.62 & $60980.18 \pm 1.62$ & 20.99 & $16.09 \pm 0.01$ & $3.14 \pm 0.17$ & $2.29 \pm 0.09$ & $2.69 \pm 0.07$ \\
$z$ & 60969.61 & $60980.20 \pm 1.62$ & 21.01 & $16.25 \pm 0.01$ & $2.22 \pm 0.10$ & $\cdots$ & $\cdots$ \\
\hline
\end{tabular}
\tablefoot{The decline rate $\gamma_{30-100}$ and $\gamma_{0-100}$ of the $z$ band are not measured because the $z$-band observations only extend to about 70 days after peak brightness.}
\end{table*}

We obtained multi-band photometric observations of SN\,2025ztn, primarily in the Sloan $ugriz$ bands with LJT. The $u$-band observations extend to only about 60 days, after which the source became too faint to be detected, while the other bands were monitored for up to $\sim$120 days after explosion. The complete photometric data set, including the ATLAS $co$-band and ZTF $gr$-band survey photometry, is shown in Figure~\ref{fig:lightcurves}.

The ATLAS and ZTF survey data provide a good constraint on the explosion epoch, within the early $gro$-band light-curve coverage. No distinct initial peak or declining tail attributable to shock cooling is identified in the available early observations of SN\,2025ztn. 

We estimated the peak magnitudes and epochs in the $g$, $c$, $r$, $o$, $i$, and $z$ bands using cubic-spline fitting. 
The associated uncertainties were derived from the interpolated measurements around the peak. 
The $u$-band observations begin at 10.42~days after explosion and show a declining trend, leaving its peak epoch and rise time poorly constrained. 
We therefore exclude this band from Table~\ref{tab:lightcurves}, which summarises the derived light-curve parameters for the remaining bands.

The inferred rise times show a clear wavelength dependence, increasing from 14.72~days in the $g$ band and 17.24~days in the $c$ band to approximately 19--21~days in the $r$, $o$, $i$, and $z$ bands. 
Although the rising branch was not observed in the $u$ band, the first $u$-band detection at 10.42~days after explosion was already followed by a clear decline. This suggests that the $u$-band maximum had likely occurred before the first observation, further supporting a rapid early evolution in the blue and near-ultraviolet bands.

Taken together, these data and the measured multi-band rise times indicate particularly rapid evolution at blue wavelengths in SN\,2025ztn, with both the upper limit on its $u$-band rise time and its measured $g$-band rise time being shorter than the approximately 20-day optical rise times commonly observed in many well-studied SNe\,IIb \citep{2015A&A...574A..60T,2019MNRAS.488.4239P,2022MNRAS.512.3195Z}. 
For example, SN\,2008ax reached $g$-band maximum in about 20.5~days, while the $B$-band rise times of SNe\,1993J and 2011dh were approximately 19.0 and 19.6, respectively \citep{1994AJ....107.1022R,2013MNRAS.433....2S}. 
In addition, the rapidly evolving SN\,2020acat reached $g$-band maximum in $16.05\pm0.82$~days \citep{2022MNRAS.513.5540M}.
An even more extreme example is SN\,2017ckj, whose $V$-band light curve reached maximum in only about 5~days.
However, \citet{2025A&A...704A.233L} suggested that its early maximum may involve prolonged shock-cooling emission from a relatively massive and extended H-rich envelope overlapping with the subsequent $^{56}$Ni-powered component, rather than tracing a purely radioactive peak.

As discussed in Section~\ref{light curve modelling}, our Arnett-like model of the bolometric light curve provides a model-dependent interpretation of its characteristic timescale.
Within this framework, a shorter effective diffusion timescale corresponds to a lower ejecta mass at fixed opacity and expansion velocity.
The low ejecta mass inferred there is therefore not independent evidence for the origin of the rapid rise.
The radial distribution of $^{56}$Ni can also affect the rising light curve \citep{2018A&A...609A.136T}, but Arnett-like model does not allow this distribution to vary and therefore cannot constrain the degree of mixing or its contribution to the short rise time.
Meanwhile, the absence of a distinct shock-cooling peak may reflect short-lived cooling emission from a low-mass H-rich outer envelope and/or fainter emission from a relatively compact progenitor \citep{2014ApJ...788..193N}.
However, this observation alone does not uniquely constrain the envelope mass or radius.

In Figure~\ref{fig:lightcurves}, the post-peak light curves show a distinct change in decline rate, most clearly in the $u$- and $g$-bands. 
The decline can be broadly divided into two phases, separated at approximately 30~days after peak brightness.
To quantify this behaviour, we performed linear fits to the post-peak data in each band and measured the decline rates over two intervals: 0--30~days ($\gamma_{0-30}$) and 30--100~days ($\gamma_{30-100}$). 
The corresponding decline rates are also listed in Table~\ref{tab:lightcurves}. 
The $g$-band shows a particularly rapid early decline, with a decline rate of $6.31~\rm {mag/100~days}$ within the first 30~days after peak, while the $r$-band declines more slowly at $4.05~\rm {mag/100~days}$. 
The decline is more rapid in the bluer bands, and the rates show a systematic decrease toward longer wavelengths. 
This trend naturally emerges as the photospheric temperature decreases after peak brightness. The peak of the spectral-energy distribution shifts toward longer wavelengths, while line blanketing by Fe-group elements suppresses the flux at blue and near-ultraviolet wavelengths \citep{2015MNRAS.453.2189D}.

Approximately 30~days after maximum light, the ordering of the decline rates in SN\,2025ztn is reversed, with the $g$ and $c$ bands declining more slowly than the $r$, $o$, and $i$ bands. A similar non-monotonic wavelength dependence has been observed in several well-studied SNe\,IIb. At approximately 100~days after explosion, the $U$- and $B$-band light curves of SNe\,2011dh and 1993J declined more slowly than their $VRI$ light curves \citep{2015A&A...580A.142E}. SN\,2013df showed a comparable behaviour from about 40~days after explosion, with its $B$ band declining more slowly than the $V$ and $R$ bands \citep{2014MNRAS.445.1647M}.

At these phases, radioactive energy deposition increasingly controls the overall luminosity decline, whereas the evolution of an individual band also depends on the fraction of the emergent flux falling within that band \citep{1982ApJ...253..785A,2015MNRAS.450.1295W}. As the ejecta become more transparent and the thermal continuum weakens, metal-line opacity and emissivity become increasingly important, with overlapping lines forming a pseudo-continuum across the optical spectrum \citep{2015MNRAS.453.2189D,2015A&A...573A..12J}. Because the $g/c$ and $r/o/i$ filters encompass different evolving line blends, their relative contributions to the optical luminosity do not necessarily change at the same rate. The slower decline of the $g$ and $c$ bands in SN\,2025ztn may therefore arise because their fractional contribution to the emergent optical flux decreases more slowly than that of the redder bands \citep{2015A&A...580A.142E}.

\subsection{Absolute light curves}

\begin{figure}
    \resizebox{\hsize}{!}{\includegraphics{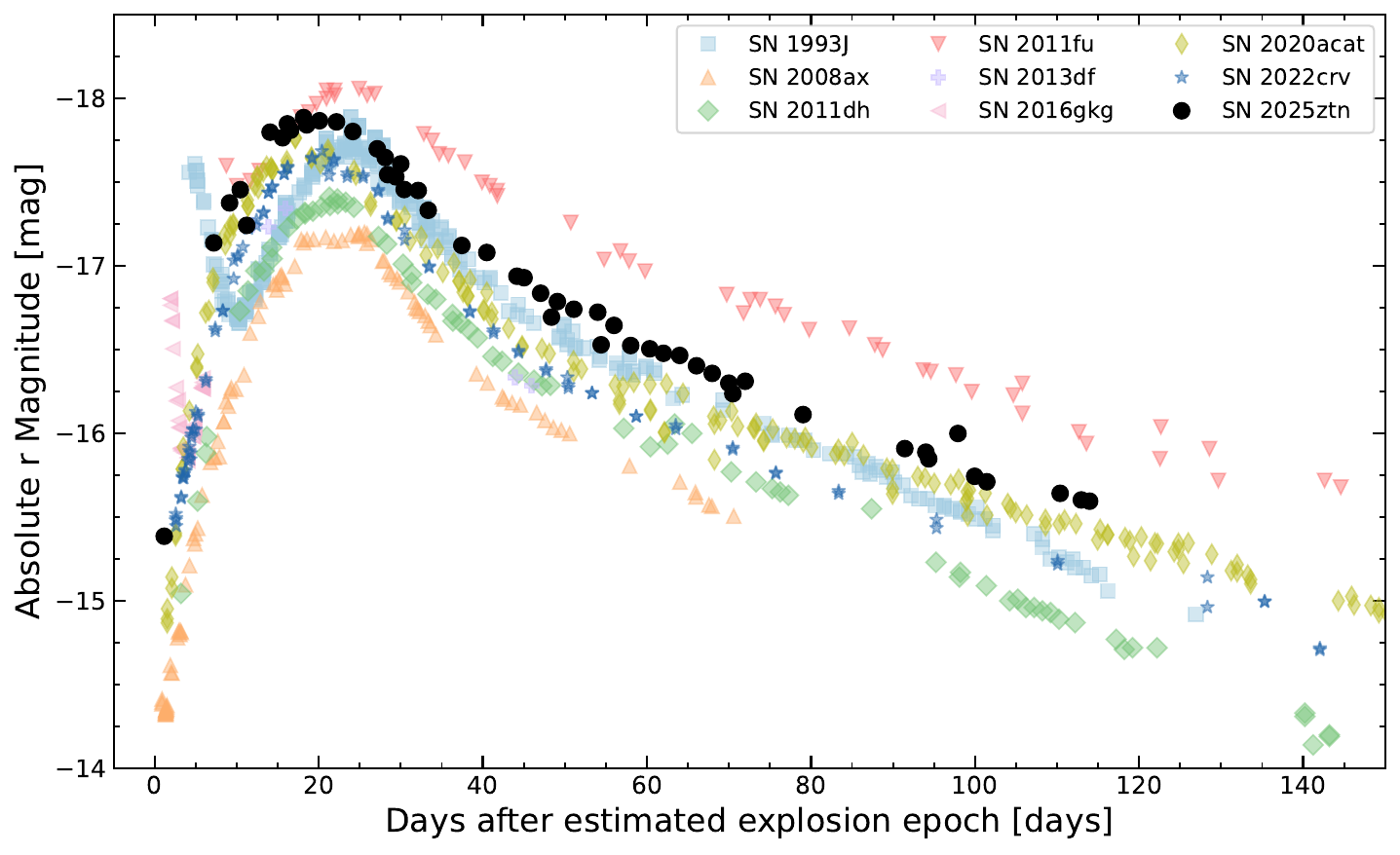}}
    \caption{Comparison of the absolute $r$-band light curve of SN\,2025ztn with those of other well-studied SNe\,IIb. The comparison sample includes SN\,1993J (blue), SN\,2008ax (orange), SN\,2011dh (green), SN\,2011fu (red), SN\,2013df (purple), SN\,2016gkg (brown), SN\,2020acat (magenta), SN\,2022crv (grey) and SN\,2025ztn (black). The absolute magnitudes of all supernovae were derived by correcting for distance modulus and reddening. The subplot in the upper-right corner shows the absolute light curves during the first 30~days.}
    \label{fig:Absolute_r_lightcurve}
\end{figure}

To compare the intrinsic luminosity evolution of SN\,2025ztn with that of other well-studied SNe\,IIb, we derived the absolute magnitudes using the adopted explosion epochs, distance moduli and total reddening. These parameters are summarised in Table~\ref{tab:comparison_sne}. Figure~\ref{fig:Absolute_r_lightcurve} shows the absolute $r$-band light curve of SN\,2025ztn compared with those of the SNe\,IIb comparison sample.
The peak absolute magnitude of SN\,2025ztn in the $r$ band is estimated to be $-17.89 \pm 0.16$ mag. 
It is nominally brighter than several classical SNe\,IIb in our comparison sample, including SN\,2008ax ($M_{\rm r} = -17.20 \pm 0.37$ mag; \citealt{taubenberger2011he}), SN\,2011dh ($M_{\rm r} = -17.41 \pm 0.31$ mag; \citealt{ergon2014optical}), SN\,2013df ($M_{\rm r} = -17.71 \pm 0.31$ mag; \citealt{2014MNRAS.445.1647M}), SN\,2016gkg ($M_{\rm r} = -17.65 \pm 0.40$ mag; \citealt{2022MNRAS.511..691G}), SN\,2020acat ($M_{\rm r} = -17.77 \pm 0.28$ mag; \citealt{2022MNRAS.513.5540M}), and SN\,2022crv ($M_{\rm r} = -17.69 \pm 0.40$ mag; \citealt{2024ApJ...974..316D}). 
Given the uncertainties, its peak luminosity is broadly comparable to that of SN\,1993J ($M_r = -17.89 \pm 0.22$ mag; \citealt{richardson2006absolute}), while it remains clearly fainter than the more luminous SN\,2011fu ($M_r = -18.06 \pm 0.18$ mag; \citealt{kumar2013light}). 
This comparison indicates that SN\,2025ztn is not a low-luminosity SN\,IIb, but instead lies among the relatively luminous members of the normal SNe\,IIb population.

\subsection{Colour evolution}

\begin{figure*}
\centering    
    \includegraphics[width=17cm]{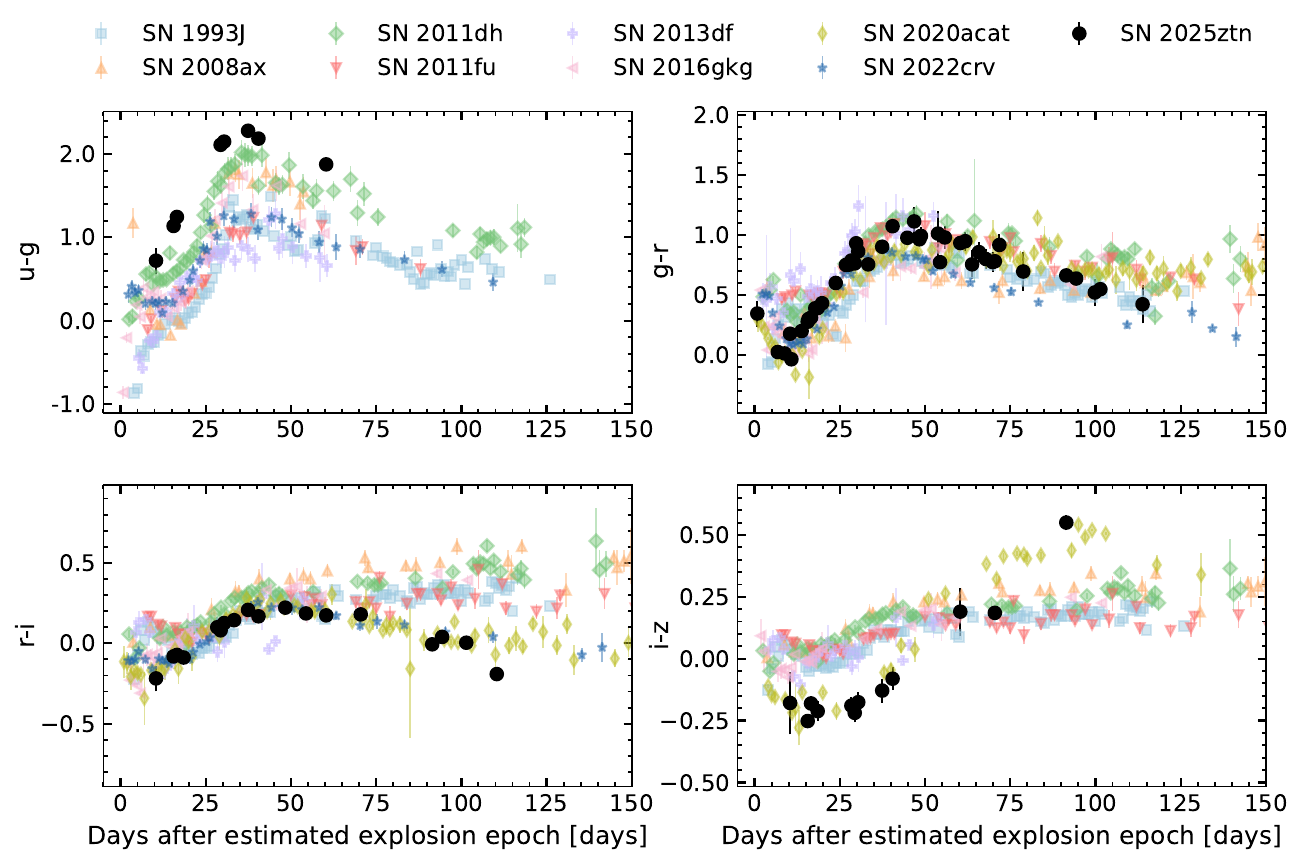}
    \caption{Colour evolution of SN\,2025ztn relative to the estimated explosion epoch, together with those of the SNe\,IIb comparison sample. All data points have been corrected for both Galactic and host-galaxy extinction.}
    \label{fig:colour_evolution}
\end{figure*}

Figure~\ref{fig:colour_evolution} presents the $u-g$, $g-r$, $r-i$, and $i-z$ colour curves of SN\,2025ztn and the comparison SNe\,IIb. 
All data points have been corrected for both Galactic and host-galaxy extinction. 
For comparison SNe\,IIb with photometry available only in Johnson--Cousins $UBVRI$ bands, we converted the relevant colour indices to the corresponding SDSS colours using the transformations given by \citet{2006A&A...460..339J}:
\begin{equation}
\begin{split}
    (u-g) =&(0.750 \pm 0.050)(U-B) + \\&(0.770 \pm 0.070)(B-V) + (0.720 \pm 0.040),
\end{split}
\end{equation}
\begin{equation}
    (g-r) = (1.646 \pm 0.008)(V-R)-(0.139 \pm 0.004),
\end{equation}
\begin{equation}
    (r-i) = (1.007 \pm 0.005)(R-I)-(0.236 \pm 0.003).
\end{equation}
It should be noted that these relations were calibrated using stellar colours; therefore, the transformed SN colours are used only for qualitative comparison.

The $(u-g)$ evolution of SN\,2025ztn is particularly distinctive. The first available measurement was obtained at approximately 10.4~days after explosion and is followed by a rapid redward evolution, reaching a maximum of approximately 2.2~mag at about 35--40~days. Over the common phase range, SN\,2025ztn is systematically redder in $(u-g)$ than the comparison SNe\,IIb. This may indicate stronger suppression of the $u$-band flux by metal-line blanketing: as the ejecta cool and recombine, the dense forest of iron-group transitions at blue and near-ultraviolet wavelengths can substantially reduce the emergent flux \citep{2015MNRAS.453.2189D,2022MNRAS.513.5540M}. Nevertheless, uncertainties in the host extinction and in the stellar-based colour transformations should also be considered, particularly because $(u-g)$ is highly sensitive to both effects.

The $(g-r)$ colour initially becomes bluer and reaches a well-defined minimum at approximately 10~days after explosion, before evolving redwards to a maximum at about 45--50~days. The $(r-i)$ curve subsequently reaches a broader red maximum at approximately 40--60~days and then evolves slowly bluewards. Over the fitted post-turnover interval, $(g-r)$ evolves bluewards at approximately $0.74~\rm mag/100~days$, faster than the corresponding rate of $0.55~\rm mag/100~days$ in $(r-i)$. In contrast, the more sparsely sampled $(i-z)$ curve continues to evolve redwards until the final available epoch, and no turnover can be established from the present data.

Unlike the distinctive $(u-g)$ evolution, the $(g-r)$, $(r-i)$, and $(i-z)$ colours of SN\,2025ztn closely follow those of SN\,2020acat over the phases covered by both objects, with the colour tracks being nearly coincident within the observational scatter. Although the limited temporal coverage of $(i-z)$ precludes a definitive comparison of its complete evolution, the overall similarity of the available colour curves suggests comparable changes in photospheric temperature, ionisation state, and flux redistribution across the optical spectrum.

\subsection{Pseudo-bolometric light curves}
\label{pseudo}
\begin{figure}
    \resizebox{\hsize}{!}{\includegraphics{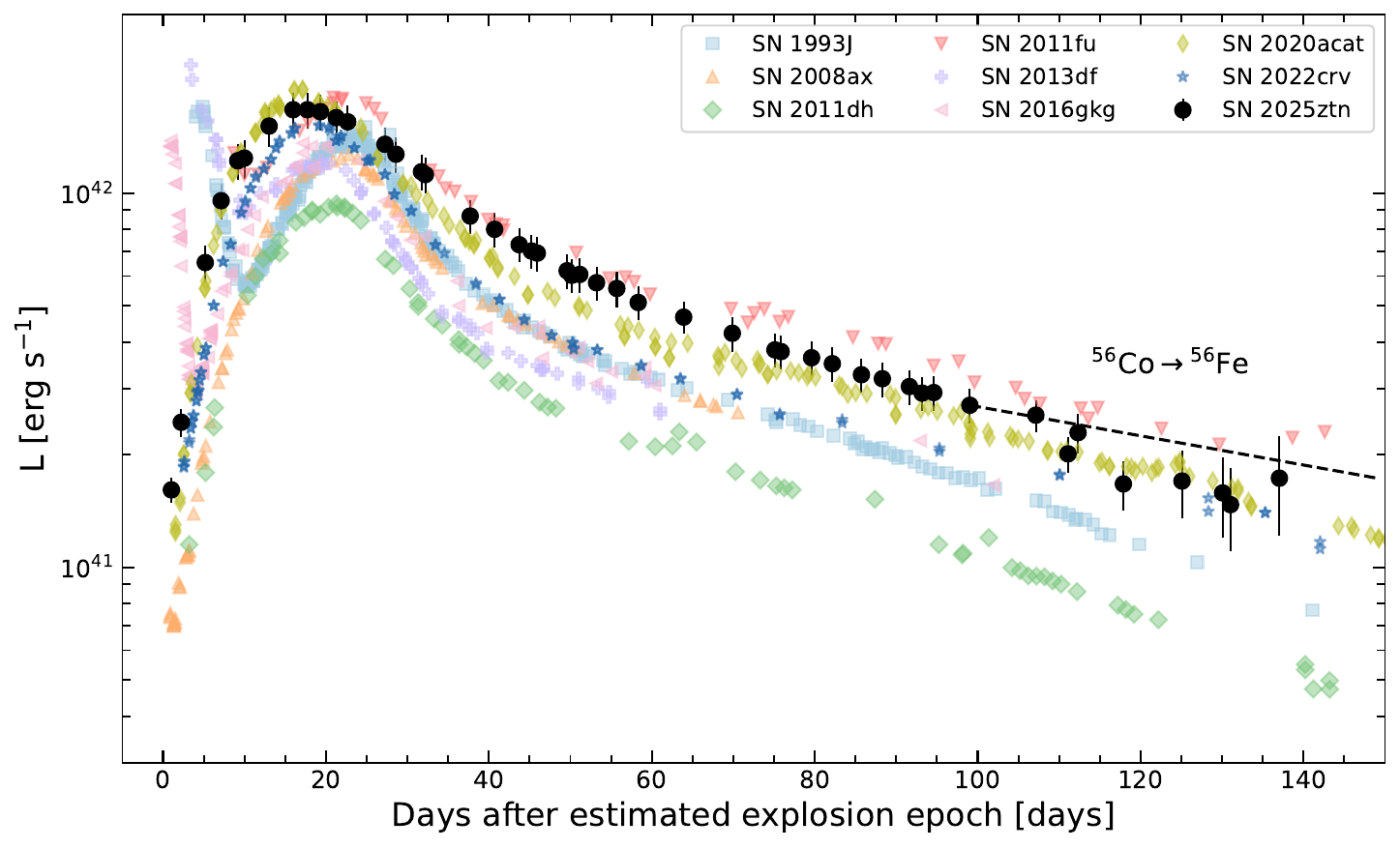}}
    \caption{Pseudo-bolometric light curve of SN\,2025ztn compared with those of the SNe\,IIb comparison sample. All light curves were constructed using the available optical photometry, covering the wavelength range from $B$ to $z$, and have been corrected for reddening and time dilation.}
    \label{fig:pseudo}
\end{figure}

SN\,2025ztn lacks $u$-band coverage during the rising phase, when the near-Ultraviolet (UV)/UV contribution to the bolometric luminosity may still be significant. \citet{2022MNRAS.513.5540M} showed that the UV contribution to the early pseudo-bolometric light curve can reach approximately 30\%. 
Therefore, extrapolating the missing early $u$-band data of SN\,2025ztn may introduce significant uncertainties. Most SNe\,IIb in the comparison sample lack complete ‌Near Infrared‌ (NIR) coverage. 
Thus, to reduce the systematic uncertainties caused by heterogeneous UV and NIR coverage among different objects, we follow the approach adopted for SN\,2022ngb \citep{2026A&A...706A.271Z} and construct the pseudo-bolometric light curve using only the optical bands from $B$ to $z$. 
The luminosities derived here should be regarded as optical pseudo-bolometric luminosities and lower limits to the true bolometric luminosity. 
The calculation was performed with the publicly available SuperBol\footnote{\url{https://github.com/mnicholl/superbol}} code \citep{2018RNAAS...2..230N}.

For SN\,2025ztn, the ATLAS $o$-band observations defined the primary sampling epochs of the optical pseudo-bolometric light curve. To improve the sampling of the early rise, we computed three additional luminosity points using early $g$-band observations as reference epochs. Missing magnitudes within the temporal coverage of each band were estimated by linear interpolation. For all SNe\,IIb in our comparison, we employed a constant colour extrapolation method relative to a reference band, thereby avoiding the subjective bias that would otherwise arise from selecting specific polynomial orders and fitting intervals for individual objects.

The resulting pseudo-bolometric light curve is shown in Figure~\ref{fig:pseudo}.
For comparison, all pseudo-bolometric luminosities have been corrected for reddening and distance moduli, while the phases have been corrected for time dilation.
The basic parameters adopted for the comparison SNe are listed in Table~\ref{tab:comparison_sne}. 
The radioactive decay of $^{56}$Co is expected to dominate the radiative energy input at late phases of supernova evolution. In Figure~\ref{fig:pseudo}, we show the theoretical $^{56}$Co decay slope as a reference for the case of complete $\gamma$-ray trapping. The late-time luminosity of SN\,2025ztn generally follows this trend, but still shows some deviations, possibly indicating that the $\gamma$-ray trapping efficiency decreases as the ejecta expand and become progressively more transparent \citep{2015MNRAS.450.1295W}. 

SN\,2025ztn reaches a peak optical luminosity of $L_{\rm {peak}}=(1.67 \pm 0.19) \times 10^{42}~{\rm {erg~s^{-1}}}$, with a corresponding rise time of about 16 days.
This rise time is slightly longer than that of SN\,2020acat, 14.6 days, but shorter than the typical rise time of $\sim20$ days commonly seen in many classical SNe\,IIb. 
The luminosity evolution of SN\,2025ztn lies between those of SN\,2011fu and SN\,2020acat and remains relatively luminous at late phases, suggesting that it synthesised a $^{56}{\rm Ni}$ mass comparable to these two events.

\subsection{Light curve modelling}
\label{light curve modelling}
\begin{figure}
    \resizebox{\hsize}{!}{\includegraphics{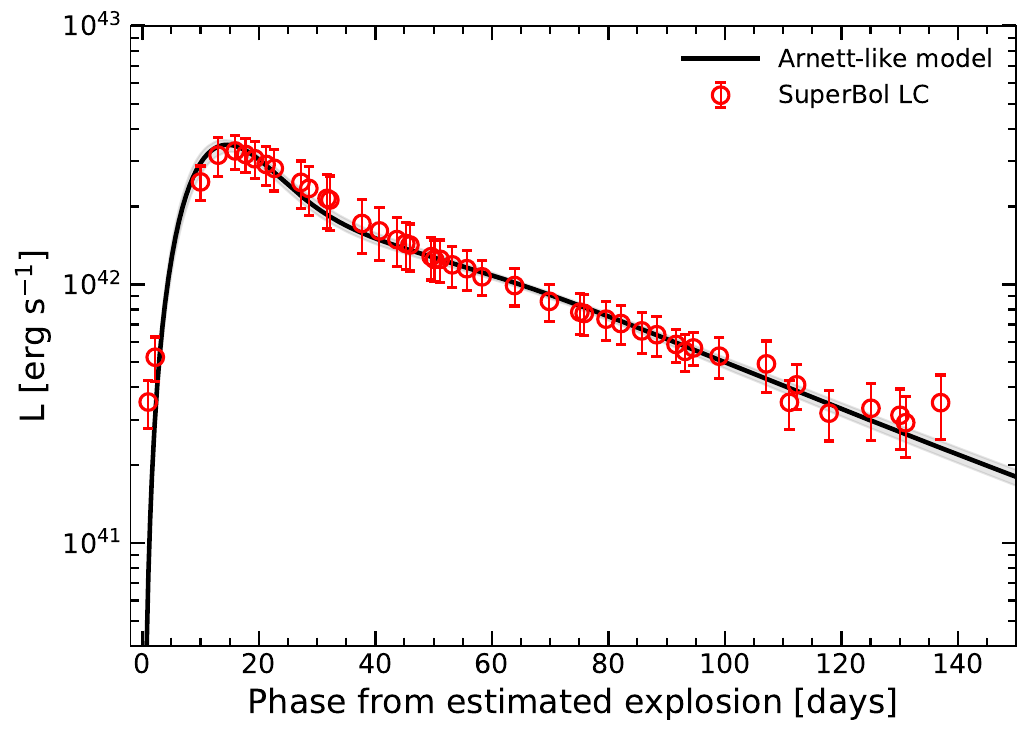}}
    \caption{Arnett-like model fit to the BB-corrected bolometric light curve of SN\,2025ztn. The red circles show the luminosities constructed with SuperBol, while the black solid curve represents the best--fitting Arnett-like model. The grey shaded region indicates the model uncertainty.}
    \label{fig:Arnett}
\end{figure}

To further constrain the key explosion parameters of SN\,2025ztn, we constructed a blackbody (BB)-corrected bolometric light curve using all available $ugcroiz$ photometric data with SuperBol and fitted it with an Arnett-like model.
Unlike the optical pseudo-bolometric light curve constructed from the $B$--$z$ bands for comparison with other SNe\,IIb in Section~4.4, the BB-corrected bolometric light curve also accounts for the estimated flux outside the observed wavelength range, resulting in a luminosity approximately twice that of the optical pseudo-bolometric light curve near maximum light.
Significant contributions from the UV and NIR wavelength regions have also been reported for other SNe\,IIb \citep{marion2014type}.

The original Arnett model \citep{1982ApJ...253..785A,1984ApJ...280..282S,1997A&A...328..203C} was developed to describe the light-curve evolution of SNe\,Ia under the assumptions of homologous expansion, radiation pressure dominance, constant opacity, and spherical symmetry. It was later extended to SE-SNe \citep{2008ApJ...673L.155V,2011MNRAS.416.3138V}. 
In this framework, the radiative output around peak brightness is mainly powered by the radioactive decay chain of $^{56}{\rm Ni}\rightarrow^{56}{\rm Co}\rightarrow^{56}{\rm Fe}$. 
The peak luminosity and diffusion timescale of the light curve can be used to estimate the $^{56}{\rm Ni}$ mass, ejecta mass, and kinetic energy \citep{2018MNRAS.476.3611G}.

Following \citet{1982ApJ...253..785A}, the time scale, $\tau_m$, determines the behaviour of the light curve. It is essentially the geometric mean of the expansion and diffusion timescales. Using $\tau_{\rm m}$, the ejecta mass can be derived as:
\begin{equation}
M_{\rm ej} = \frac{1}{2}\frac{\beta c}{\kappa_{\rm opt}}v_{\rm ph}\tau_m^2,
\label{eq7}
\end{equation}
where $\beta = 13.8$ is an integration constant, $c$ is the speed of light, and $v_{\rm ph}$ is the photospheric velocity. The velocity of Fe~\textsc{ii}~$\lambda5169$ near maximum brightness is commonly used as a proxy for the photospheric velocity \citep{2005A&A...437..667D}. As measured in Section~\ref{profile}, we adopt $v_{\rm ph}\approx6900~{\rm km~s^{-1}}$ for SN\,2025ztn. Following common assumptions for SE-SNe \citep{2016MNRAS.457..328L,2022MNRAS.513.5540M}, we take the optical opacity to be $\kappa_{\rm opt}=0.06~{\rm cm^2~g^{-1}}$. Under the assumption of spherical symmetry, the kinetic energy can be estimated as:
\begin{equation}
E_{\rm K} \simeq \frac{3}{5}\frac{M_{\rm ej}v_{\rm ph}^{2}}{2}.
\label{eq8}
\end{equation}

The original Arnett model assumes that the radioactive energy is fully trapped by the ejecta. However, the late-time light curve often shows a steeper decline than expected under complete trapping. For the late-time tail, we therefore introduce the formalism proposed by \citet{1997A&A...328..203C} for SE-SNe:
\begin{equation}
L(t)=L_0(t)\left[1-\exp\left(-\frac{T_0^2}{t^2}\right)\right],
\end{equation}
where $T_0$ is the full-trapping characteristic timescale, defined as
\begin{equation}
T_0 =
\left(
\frac{C\kappa_{\gamma}M_{\rm ej}^{2}}{E_{\rm K}}
\right)^{1/2}.
\end{equation}
Here, $C$ is a dimensionless structure constant that depends on the ejecta density profile, with a typical value of $C \sim 5$, and $\kappa_\gamma$ is the gamma-ray opacity, which is adopted to be $\kappa_\gamma = 0.027\,\mathrm{cm^2\,g^{-1}}$ \citep{2015MNRAS.450.1295W}.

The Arnett-like model was fitted using a Markov Chain Monte Carlo (MCMC) method, with $M_{\rm Ni}$, $\tau_m$, and $T_0$ as free parameters and uniform priors adopted for all three parameters. The best--fitting parameters are $M_{\rm Ni}=0.144^{+0.007}_{-0.007}~M_\odot$, $\tau_m=12.36^{+1.15}_{-1.07}$~days, and $T_0=99.77^{+6.84}_{-6.24}$~days. The corresponding ejecta mass and kinetic energy are $M_{\rm ej}=1.36^{+0.27}_{-0.23}~M_\odot$ and $E_{\rm K}=0.39^{+0.08}_{-0.06}\times10^{51}$~erg, respectively. The best--fitting model is shown in Figure~\ref{fig:Arnett}, and the corresponding MCMC corner plot is presented in Appendix~\ref{appendix A}.

The inferred $^{56}$Ni mass is sensitive to the adopted bolometric luminosity and may significantly affect by the precision of the BB-correction.
In contrast, the ejecta mass and kinetic energy are less sensitive to the luminosity normalisation but may still be affected if the correction alters the inferred diffusion timescale.

\begin{figure}
    \resizebox{\hsize}{!}{\includegraphics{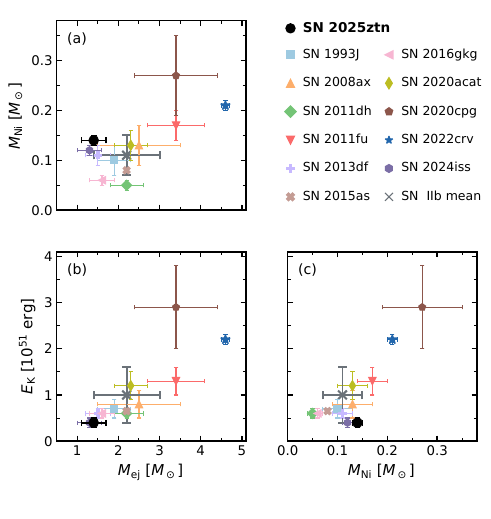}}
    \caption{Explosion parameters of SN\,2025ztn (black circles) compared with other SNe\,IIb (coloured symbols). Grey crosses show the SN\,IIb sample means and standard deviations from \citet{2016MNRAS.457..328L}. The comparison values are listed in Table~\ref{tab:arnett_parameters}.}
    \label{fig:explosion_parameters}
\end{figure}

\begin{table*}
\centering
\caption{Physical parameters derived from Arnett-like model fits.}
\label{tab:arnett_parameters}
\begin{tabular}{lcccccc}
\hline
SN IIb &
$v_{ph}$&
$M_{\rm Ni}$ &
$M_{\rm ej}$ &
$E_{\rm K}$ &
$\kappa_{\rm opt}$&
References\\
&
($\rm km~s^{-1}$)&
($M_\odot$) &
($M_\odot$) &
($\rm 10^{51}~erg$) &
($\rm cm^2~g^{-1}$)&
\\
\hline
SN\,2025ztn & 6900 & $0.14 \pm 0.01$ & $1.4 \pm 0.3$ & $0.4 \pm 0.1$ & 0.06 &This work\\
SN\,1993J   & 8000 & $0.10 \pm 0.03$ & $1.9 \pm 0.4$ & $0.7 \pm 0.2$ & 0.06 & 1\\
SN\,2008ax  & 7500 & $0.13 \pm 0.04$ & $2.5 \pm 1.0$ & $0.8 \pm 0.3$ & 0.06 & 1\\
SN\,2011dh  & 6500 & $0.05 \pm 0.01$ & $2.2 \pm 0.4$ & $0.6 \pm 0.1$ & 0.06 & 1\\
SN\,2011fu  & 8000 & $0.17 \pm 0.03$ & $3.4 \pm 0.7$ & $1.3 \pm 0.3$ & 0.06 & 1\\
SN\,2013df  & 8000 & $0.11 \pm 0.02$ & $1.5 \pm 0.3$ & $0.6 \pm 0.1$ & 0.06 & 1\\
SN\,2015as  & 7000 & $0.08$ & 2.2 & 0.65 & 0.07 & 2\\
SN\,2016gkg & 8000 & $0.06 \pm 0.01$ & $1.6 \pm 0.3$ & $0.6 \pm 0.1$ & 0.06 & 1\\
SN\,2020acat& 10000 & $0.13 \pm 0.03$ & $2.3 \pm 0.4$ & $1.2 \pm 0.3$ & 0.06 & 1\\
SN\,2020cpg & 12500 & $0.27 \pm 0.08$ & $3.4 \pm 1.0$ & $ 2.9 \pm 0.9$ & 0.06 & 3\\
SN\,2022crv & 7000 & $0.21 \pm 0.01$ & $4.6 \pm 0.1$ & $2.2 \pm 0.1$ & 0.07 & 4\\
SN\,2024iss & 7500 & $0.12 \pm 0.01$ & $1.3 \pm 0.3$ & $0.4 \pm 0.1$ & 0.07 & 5\\
SN\,IIb mean & 8300 & $0.11 \pm 0.04$ & $2.2 \pm 0.8$ & $1.0 \pm 0.6$ & - & 6\\

\hline
\end{tabular}
\tablefoot{(1) \cite{2022MNRAS.513.5540M};
(2) \cite{2018MNRAS.476.3611G};
(3) \cite{2021MNRAS.506.1832M};
(4) \cite{2024ApJ...974..316D};
(5) \cite{2026A&A...710A..33C};
(6)~\cite{2016MNRAS.457..328L}}
\end{table*}

Arnett-like models have been widely used to model the pseudo-bolometric light curves of SE-SNe, and they are commonly adopted as a semi-analytic approach to estimate the synthesised $^{56}{\rm Ni}$ mass, ejecta mass, and kinetic energy. 
The explosion parameters of SN\,2025ztn are compared with those of several well-studied SNe\,IIb in Figure~\ref{fig:explosion_parameters}, using the values listed in Table~\ref{tab:arnett_parameters}.

In a statistical study of 38 SE-SNe, \citet{2016MNRAS.457..328L} found that SNe\,IIb constitute a relatively homogeneous subclass and have the lowest average values of $M_{\rm Ni}$, $M_{\rm ej}$, and $E_{\rm K}$ among all SE-SN subtypes. Their mean values are $M_{\rm Ni}=0.11\pm0.04~M_\odot$, $M_{\rm ej}=2.2\pm0.8~M_\odot$, and $E_{\rm K}=(1.0\pm0.6)\times10^{51}{\rm erg}$. 
For SN\,2025ztn, we estimate $M_{\rm Ni}=0.14\pm0.01~M_\odot$, which is slightly higher than the average value for SNe\,IIb and is comparable to those inferred for SN\,2008ax and SN\,2020acat.

In contrast, the inferred ejecta mass and kinetic energy of SN\,2025ztn lie toward the low end of the comparison sample. 
They are lower than those of most classical SNe\,IIb and are comparable only to a few rapidly evolving, low-ejecta-mass events such as SN\,2024iss. 
Such a low ejecta mass suggests that the progenitor had lost most of its H-rich envelope before core collapse. 
A smaller ejecta mass naturally leads to a shorter effective diffusion timescale, resulting in a faster rise and a more rapid post-peak evolution.

It should be noted that the values of $M_{\rm ej}$ and $E_{\rm K}$ derived from Arnett-like modelling are sensitive to the adopted optical opacity.
According to Equations~\ref{eq7} and \ref{eq8}, increasing the optical opacity from $0.06~{\rm cm^2~g^{-1}}$ to $0.07~{\rm cm^2~g^{-1}}$ would reduce the inferred $M_{\rm ej}$ and $E_{\rm K}$ by approximately 14\%. 
In this case, the ejecta mass and kinetic energy of SN\,2025ztn would place it even more clearly among the low-ejecta mass SNe\,IIb in the comparison sample. 
Therefore, although different choices of opacity, photospheric velocity, and model implementation may introduce systematic differences among literature estimates, SN\,2025ztn can still be regarded as a rapidly evolving SN\,IIb with a relatively low ejecta mass and low kinetic energy.

\section{Spectroscopy}
\label{spectroscopy}

\subsection{Spectral sequence}

\begin{figure*}[t]
    \sidecaption    
    \includegraphics[width=12cm]{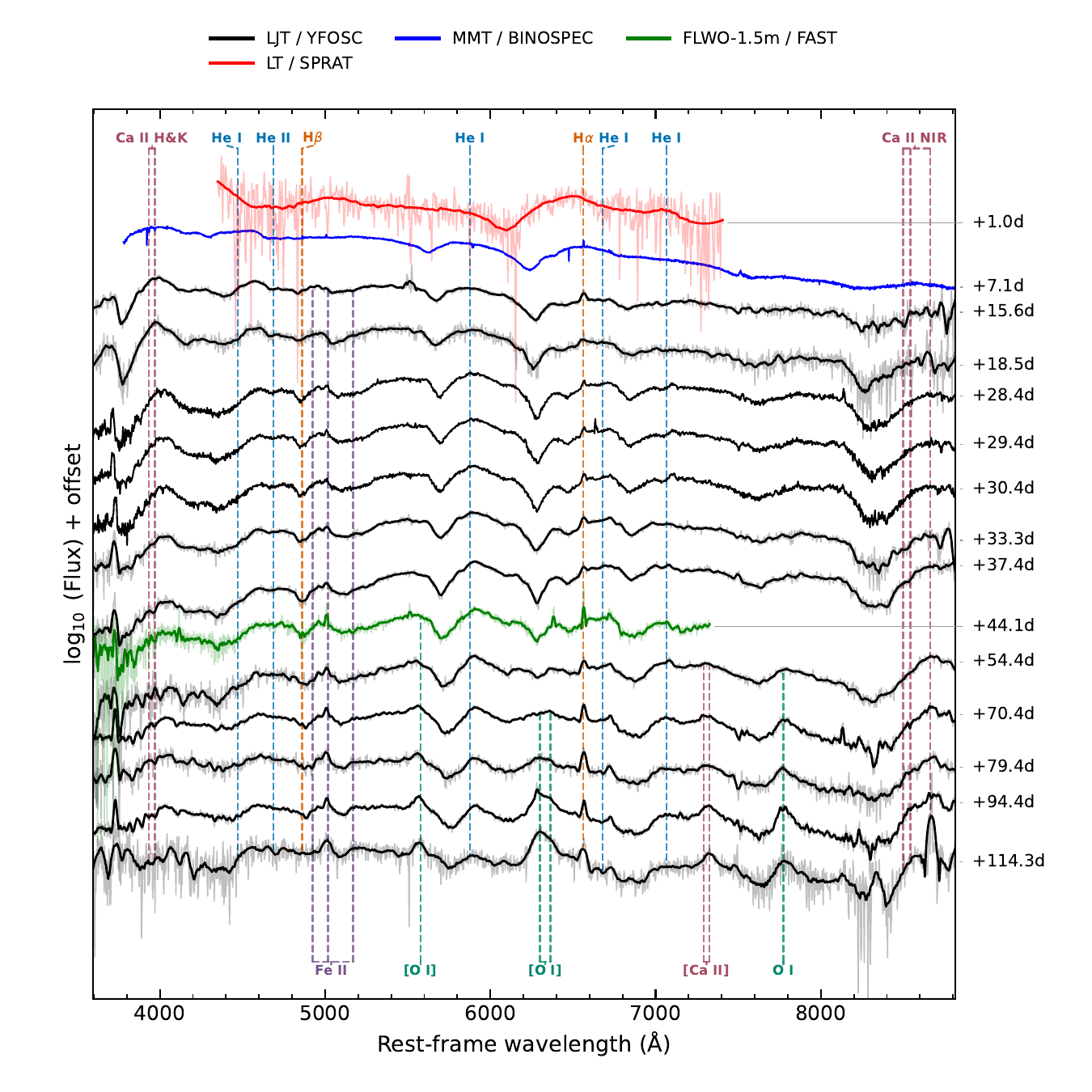}
    \caption{Spectral sequence of SN\,2025ztn. All spectra have been shifted to the rest frame and vertically shifted for clarity. The phases, measured relative to the adopted explosion epoch ($\rm {MJD}=60959.19\pm0.14$), are indicated on the right-hand side. Dashed vertical lines mark the rest--frame wavelengths of prominent spectral features. Spectra obtained with LJT/YFOSC are shown in black, the LT/SPRAT spectrum in red, the MMT/BINOSPEC spectrum in blue, and the FLWO-1.5m/FAST spectrum in green. Spectra with relatively low signal-to-noise ratios were smoothed using a Savitzky--Golay filter for display purposes.}
    \label{fig:spectral_sequences}
\end{figure*}

In Figure~\ref{fig:spectral_sequences}, we present the spectral evolution of SN\,2025ztn from approximately 1~day after explosion through the transition toward the nebular phase. All spectra have been shifted to the rest frame. 
The first spectrum of SN\,2025ztn was acquired with SPRAT on the Liverpool Telescope on 2025 October 12 (MJD = 60960.15).
At this early epoch, the spectrum is dominated by a broad H$\alpha$ P-Cygni profile, indicating the high-velocity photospheric conditions that are typical shortly after explosion.

As the ejecta continue to expand, the outer layers cool rapidly. By +7.1~days after explosion, fitting the continuum regions of the spectrum gives a blackbody temperature of approximately $9300~{\rm K}$. 
At this phase, P-Cygni features attributable to H$\alpha$ and He~\textsc{i}~$\lambda5876$ can already be identified. Several narrow emission lines, including H$\alpha$, [O~\textsc{ii}], [O~\textsc{iii}], and [S~\textsc{ii}], are also superposed on the SN spectrum. Their narrow widths and persistence from the earliest epochs indicate that they most likely originate from ionised gas in the host galaxy rather than from the SN ejecta. H$\beta$ associated with the SN is not clearly detected, probably because it is weaker than H$\alpha$ and is affected by line blanketing and blending with Fe~\textsc{ii} features. 
By approximately 15~days after explosion, the main photospheric features are well developed. 
The blue part of the spectrum is dominated by the broad Ca~\textsc{ii} H\&K $\lambda\lambda3934,3969$ feature and a forest of Fe~\textsc{ii} features, while the red part is relatively sparse, with the Ca~\textsc{ii} near-infrared triplet ($\lambda\lambda8498, 8542, 8662$) being the most prominent feature. 
A weak Na~\textsc{i} D absorption originating from the host galaxy is also detected, which is used to constrain the line-of-sight extinction toward the supernova (see Section~\ref{reddening}).

At phases later than about 90~days after explosion, SN\,2025ztn gradually transitions into the nebular phase.
The [Ca~\textsc{ii}]~$\lambda\lambda7291, 7324$, together with a series of oxygen lines such as [O~\textsc{i}]~$\lambda\lambda6300,6364$ and O~\textsc{i}~$\lambda7774$, gradually become clearly visible. These features strengthen with time as the ejecta become increasingly optically thin.

\subsection{Comparison of type IIb SN spectra}

\begin{figure*}
    \sidecaption    
    \includegraphics[width=12cm]{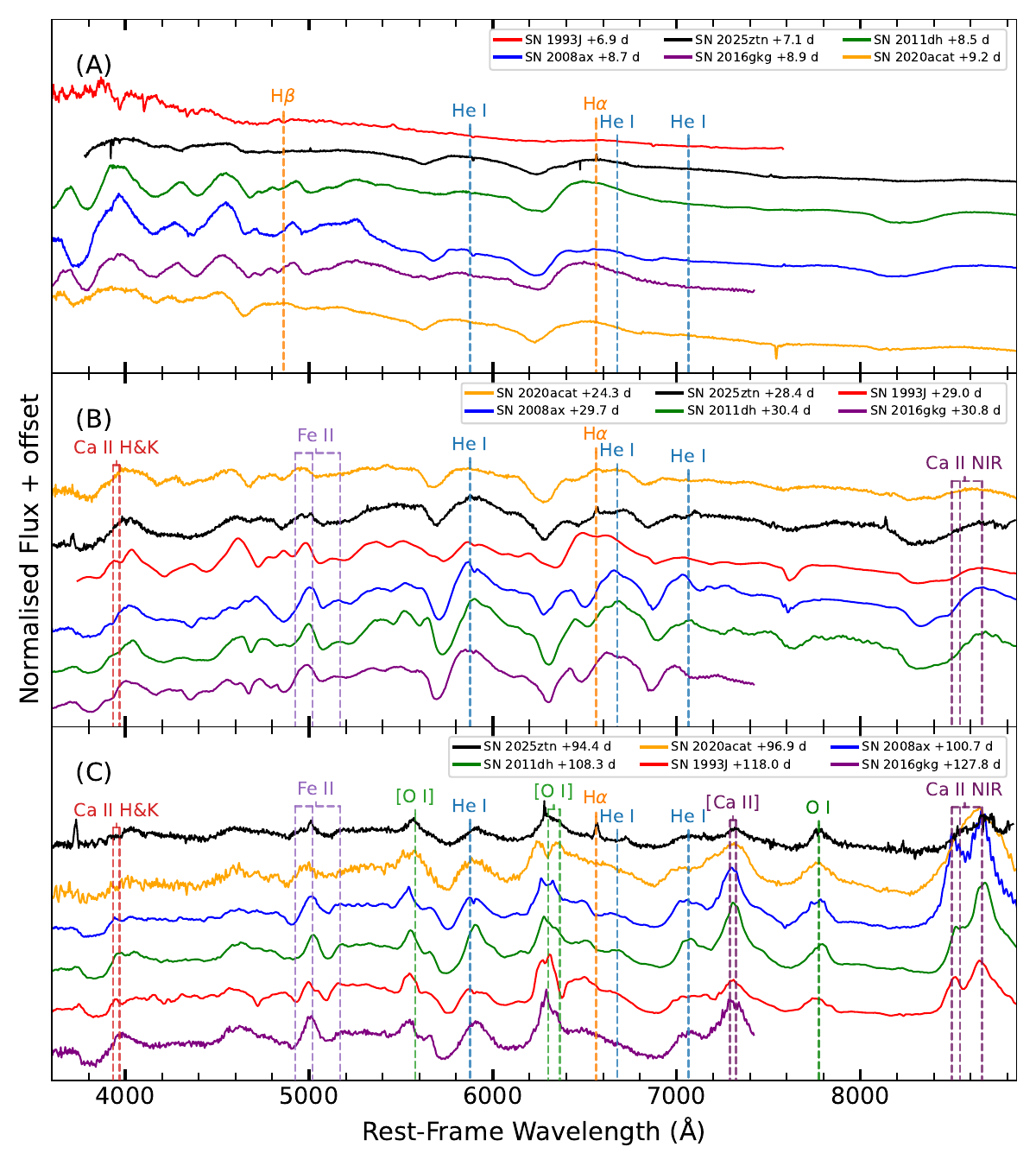}
    \caption{Optical spectral comparison of SN\,2025ztn with several well-studied SNe\,IIb at early, intermediate, and late phases. The phases, measured relative to the corresponding explosion epochs, are shown in the legends of the individual panels. All spectra have been shifted to the rest frame. The dashed vertical lines mark the rest--frame wavelengths of selected prominent spectral features.}
    \label{fig:comparison}
\end{figure*}
To place SN\,2025ztn in the context of the SNe\,IIb population, we retrieved a sample of well-studied SNe\,IIb from WISeREP \citep{2012PASP..124..668Y}, including SN\,1993J, SN\,2008ax, SN\,2011dh, SN\,2016gkg and SN\,2020acat. 
In Figure~\ref{fig:comparison}, we compare the spectra of SN\,2025ztn with those of the comparison objects at similar evolutionary phases.
All spectra have been shifted to the rest frame of their host galaxies. 
The comparison is divided into early, photospheric, and near nebular phases, corresponding to panels A, B, and C, respectively.

Among the comparison objects, the early spectrum of SN\,2025ztn most closely resembles that of SN\,2020acat, with both showing broad, shallow optical features and little structure in the Fe~\textsc{ii} region.
The spectral structure of SN\,2025ztn is more pronounced than that of SN\,1993J, but less distinct than in SNe\,2008ax, 2011dh, and 2016gkg.
These differences in metal-line structure may reflect variations in the temperature and ionisation state of the outer ejecta.

At the photospheric phase, around +30~days after explosion, SN\,2025ztn shows the typical type~IIb transition toward helium-dominated spectra. The He~\textsc{i}~$\lambda5876$ and He~\textsc{i}~$\lambda7065$ features are clearly visible, while H$\alpha$ is still detected as a broad P-Cygni feature. 
The coexistence of clear He~\textsc{i} features and residual H$\alpha$ absorption is consistent with the normal spectroscopic evolution of SNe\,IIb.
Compared with the other SNe\,IIb, one notable property of SN\,2025ztn is that its spectral features remain somewhat smoother. 
In particular, the region around 4300~\AA\ shows little small-scale structure in SN\,2025ztn. 
By contrast, several comparison objects, such as SNe\,2008ax and 2016gkg, display more complex absorption features in this wavelength range, where blends of Fe~\textsc{ii}, Mg~\textsc{ii}, and other metal lines are expected to contribute. 
In addition, the Ca~\textsc{ii} near-infrared triplet in SN\,2025ztn is present but not as dominant as in some comparison objects. 
The smoother appearance of SN\,2025ztn may reflect weaker metal-line absorption, differences in the ionisation state, or a greater degree of line blending.

At the later phase, around +100~days after explosion, the spectrum of SN\,2025ztn has entered the transitional phase toward the nebular phase. 
It shows prominent emission features, including [O~\textsc{i}]~$\lambda\lambda6300,6364$, [Ca~\textsc{ii}]~$\lambda\lambda7291, 7324$, O~\textsc{i}~$\lambda7774$, and the Ca~\textsc{ii} near-infrared triplet.
At this phase, SN\,2025ztn broadly resembles the comparison SNe\,IIb, indicating that its late-time spectral morphology is consistent with the type~IIb class. However, SN\,2025ztn still differs in detail. 
Residual He features such as He~\textsc{i}~$\lambda5876$ and He~\textsc{i}~$\lambda7065$ are also still present, but their absorption components are shallower than in several comparison SNe\,IIb.
Its [O~\textsc{i}] and [Ca~\textsc{ii}] features are relatively broad and smooth, while some of the comparison objects, particularly SN\,1993J, SN\,2008ax, and SN\,2011dh, display sharper and more structured emission peaks. 
The Ca~\textsc{ii} NIR region in SN\,2025ztn is also strong, but the relative line contrast and substructure differ somewhat from the comparison sample. 
These differences may reflect variations in the excitation and ionisation conditions, as well as in the relative contributions of line emission and the residual photospheric continuum.
Differences in line blending and the phases of the comparison spectra may also contribute to the observed diversity.

Taken together, these comparisons show that SN\,2025ztn follows the characteristic spectral evolution of SNe\,IIb, but with less pronounced blue-region structure at early and photospheric phases.
At later phases, the main differences concern the absorption depths of residual He~\textsc{i} features and the relative prominence and profiles of oxygen and calcium emission.
These distinctions reflect diversity in spectral-line properties within the type~IIb class rather than a departure from its characteristic evolution.
In the context of the low ejecta mass inferred from the light-curve modelling, this may point to relatively low-mass line-forming regions , with the metal-emitting material distributed smoothly over a broad velocity range rather than concentrated in sharply defined components.

\subsection{Line profile}
\label{profile}
\begin{figure*}
    \centering
    \includegraphics[width=17cm]{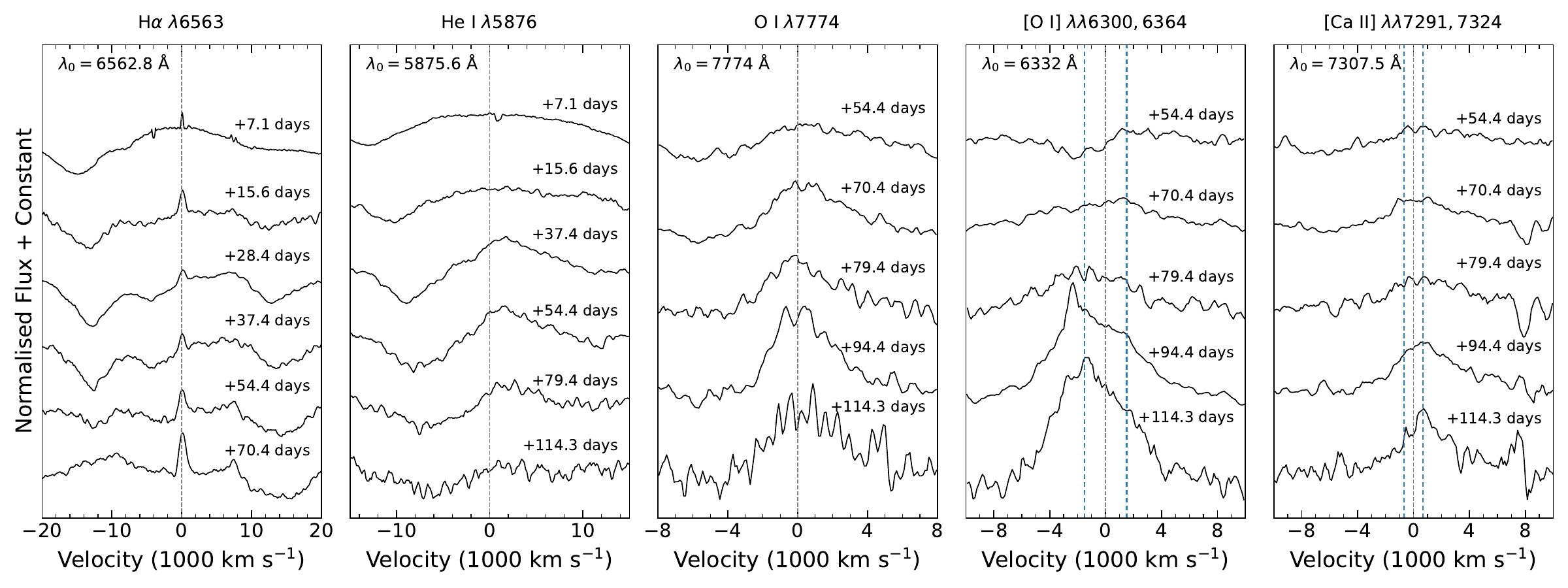}
    \caption{Evolution of profiles of H$\alpha$, He~\textsc{i}~$\lambda5876$, O~\textsc{i}~$\lambda7774$, [O~\textsc{i}]~$\lambda\lambda6300,6364$, and [Ca~\textsc{ii}]~$\lambda\lambda7291,7324$ in SN\,2025ztn. The spectra have been slightly smoothed, normalised by a local linear pseudo-continuum, and vertically shifted for clarity. Selected epochs are shown for each feature in chronological order from top to bottom, with phases in days after explosion labelled alongside the profiles. The reference wavelengths $\lambda_0$ are indicated in each panel; arithmetic-mean wavelengths are adopted for the doublets. Grey dashed lines mark zero velocity, while blue dashed lines indicate the rest wavelengths of the individual doublet components.}
    \label{line_profile}
\end{figure*}

Figure~\ref{line_profile} presents the evolution of the line profiles of H$\alpha$, He~\textsc{i}~$\lambda5876$, O~\textsc{i}~$\lambda7774$, [O~\textsc{i}]~$\lambda\lambda6300,6364$, and [Ca~\textsc{ii}]~$\lambda\lambda7291,7324$ in SN\,2025ztn. 
At +7.1~days after explosion, H$\alpha$ exhibits a broad profile with a clear blueshifted absorption component.
The absorption remains detectable through +54.4~days, but becomes much less distinct by +70.4~days.
At the epochs covered by both panels, the He~\textsc{i}~$\lambda5876$ absorption minimum occurs at a smaller blueshift than that of H$\alpha$.
This ordering is consistent with hydrogen absorption forming predominantly at higher ejecta velocities than helium absorption.

At approximately +50~days after explosion, the supernova enters the transition from the photospheric to the nebular phase, as the photosphere recedes into deeper, lower-velocity layers. 
At this stage, the He~\textsc{i} becomes stronger and emerges as the dominant spectral feature. 
As the optical depth decreases, deeper ejecta layers become visible, and radioactive energy deposition helps to excite the emerging metal lines. 
Following the emergence of O~\textsc{i}~$\lambda7774$, nebular metal lines such as [O~\textsc{i}]~$\lambda\lambda6300,6364$ and [Ca~\textsc{ii}]~$\lambda\lambda7291, 7324$ become increasingly prominent. 
The [O~\textsc{i}] profile of SN\,2025ztn does not exhibit a clear separated double-peaked emission structure. 
Instead, the [O~\textsc{i}]~$\lambda6364$ component appears mainly as a small shoulder on the red side of the stronger $\lambda6300$ component. 
At +94.4~days, a weak bump is visible on the blue side of the [O~\textsc{i}] profile at approximately 6280~\AA, corresponding to a blueshift of about $-1000~\rm {km~s^{-1}}$ relative to [O~\textsc{i}]~$\lambda6300$. 
A possible counterpart is also discernible at +114.3~days, although it is less distinct.
If intrinsic to the SN, this feature could arise from locally enhanced emission from an oxygen-rich clump moving towards the observer.

The [Ca~\textsc{ii}]~$\lambda\lambda7291, 7324$ emission complex develops more slowly than [O~\textsc{i}] during the transition to the nebular phase. 
In the two latest spectra of SN\,2025ztn, the [Ca~\textsc{ii}] feature has not yet fully developed, but a blended emission peak can be identified, showing some indication of asymmetry.

The O~\textsc{i}~$\lambda7774$ profile shows a shallow depression near zero velocity at $+94.4$~days, with a similar structure tentatively visible at $+114.3$~days. 
If intrinsic, this feature could indicate a non-uniform distribution of oxygen-line emissivity in projected velocity space, with relatively weaker emission from material near zero line-of-sight velocity than from the blueshifted and redshifted components, resulting in a flux depression near the rest wavelength of O~\textsc{i}~$\lambda7774$.
Newly formed dust would preferentially attenuate emission from the receding ejecta, suppressing the red wing rather than producing an isolated central depression \citep{2009MNRAS.397..677T}. CSM interaction can produce flat-topped emission from an expanding shocked shell, or double-peaked profiles under suitable geometrical and optical-depth conditions \citep{2000AJ....120.1499M,2005ApJ...622..991F}.
However, no clear emergence or strengthening of a broad H$\alpha$ component is observed in the late-time spectra to independently support CSM interaction.
Given the limited signal-to-noise ratio of our latest spectra, the origin of the central depression remains uncertain.

\subsection{Line velocity evolution}
\begin{figure}
    \resizebox{\hsize}{!}{\includegraphics{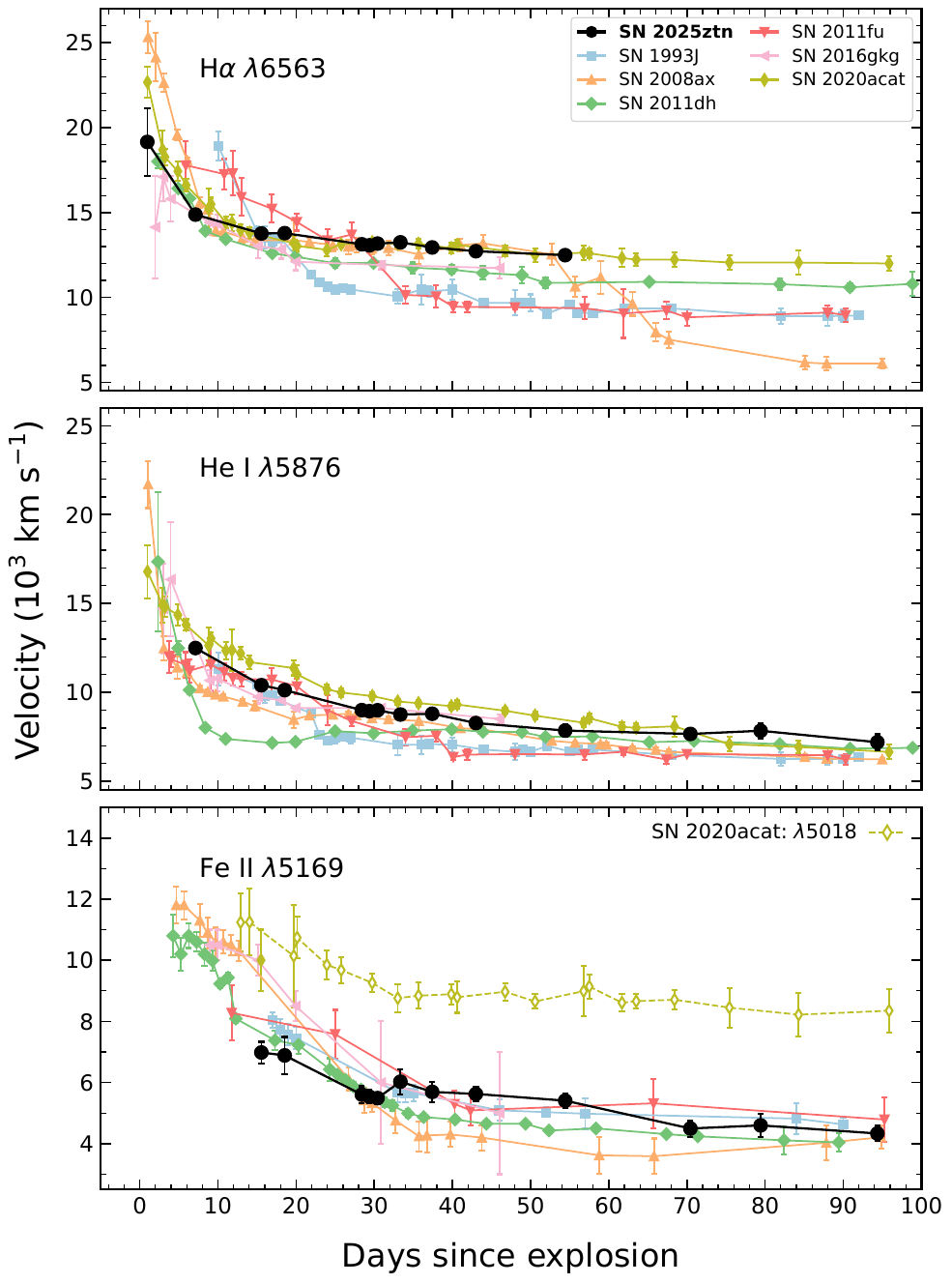}}
    \caption{Velocity evolution of H$\alpha$, He~\textsc{i}~$\lambda5876$, and Fe~\textsc{ii}~$\lambda5169$ (from top to bottom) in SN\,2025ztn, compared with other SNe\,IIb. Different colours and symbols identify different SNe IIb. The velocities are inferred from the absorption minima of the corresponding P-Cygni profiles, with error bars indicating the adopted uncertainties. Open diamonds in the bottom panel denote the Fe~\textsc{ii}~$\lambda5018$ measurements of SN\,2020acat. Epochs are measured relative to the adopted explosion dates.}
    \label{line_velocities}
\end{figure}

Figure~\ref{line_velocities} presents the velocity evolution of H$\alpha$, He~\textsc{i}~$\lambda5876$, and Fe~\textsc{ii}~$\lambda5169$ in SN\,2025ztn, with epochs measured relative to the adopted explosion date.
The velocities were derived from the absorption minima of the P-Cygni profiles after correcting for the host-galaxy redshift.
The local profiles were normalised by a linear pseudo-continuum and fitted with a double-Gaussian model to describe the absorption trough and nearby emission or blended features.
The model parameters and statistical velocity uncertainties were estimated using an MCMC procedure.

For comparison, the H$\alpha$ and He~\textsc{i}~$\lambda5876$ velocities of SNe\,1993J, 2008ax, 2011dh, 2011fu, 2016gkg, and 2020acat were digitised from Figure~9 of \citet{2022MNRAS.513.5540M}.
For Fe~\textsc{ii}~$\lambda5169$, we adopted the machine-readable measurements of SNe\,1993J, 2008ax, 2011dh, and 2011fu from \citet{2016ApJ...827...90L}, supplemented by the SN\,2016gkg measurements digitised from Figure~7 of \citet{2019MNRAS.485.1559P}.
For SN\,2020acat, the complex structure of the iron-line region and spectral noise limited the velocity measurements of Fe~\textsc{ii}~$\lambda5169$ \citep{2022MNRAS.513.5540M}.
We therefore include the Fe~\textsc{ii}~$\lambda5018$ sequence as a supplementary tracer of its iron-line velocity evolution, distinguished by open symbols.

The H$\alpha$ velocity of SN\,2025ztn decreases from approximately $19100~{\rm km~s^{-1}}$ at +1.0~days to $15000~{\rm km~s^{-1}}$ at +7.1~days, followed by a slower decline to $12500~{\rm km~s^{-1}}$ at +54.4~days.
Although its early H$\alpha$ velocity is relatively modest compared with several comparison objects, SN\,2025ztn lies towards the higher-velocity end of the sample after approximately +30~days.
The He~\textsc{i}~$\lambda5876$ velocity decreases from approximately $12500~{\rm km~s^{-1}}$ at +7.1~days to $7200~{\rm km~s^{-1}}$ at +94.4~days, generally occupying an intermediate position within the comparison SNe\,IIb.

The Fe~\textsc{ii}~$\lambda5169$ velocity decreases from approximately $7000~{\rm km~s^{-1}}$ at +15.6~days to $4300~{\rm km~s^{-1}}$ at +94.4~days.
At around +15--20~days, it lies towards the lower end of the comparison sample, whereas by approximately +30~days it becomes comparable to those of SNe\,2008ax and 2011dh.
The relatively low near-maximum Fe~\textsc{ii} velocity provides the characteristic photospheric velocity adopted in our light-curve modelling.
Together with the inferred low ejecta mass, it implies a relatively low kinetic energy within the assumptions of that model.

Where all three lines are measured, their velocities follow
$v_{\rm H\alpha}>v_{\rm He\,I}>v_{\rm Fe\,II}$.
This ordering is consistent with H$\alpha$ absorption sampling higher-velocity ejecta than the He and Fe features, as commonly observed in SNe\,IIb \citep{ergon2014optical}.

\section{Discussion}
\label{discussion}
\subsection{Oxygen mass}

The oxygen emission lines in nebular phase spectra can trace the oxygen-rich material synthesised during helium burning and subsequent evolutionary stages of the progenitor, thereby providing constraints on the progenitor mass. 
In the high-density limit and assuming no additional pumping mechanisms, \cite{1986ApJ...310L..35U} derived the minimum oxygen mass required to produce the observed [O~\textsc{i}] emission as:
\begin{equation}
M_{\rm oxygen} = 10^{8} F([\rm {O}~\mbox{\textsc{i}}]) D^{2}
\exp\left(\frac{2.28}{T_4}\right)~M_\odot.
\label{eq11}
\end{equation}
F([O~\textsc{i}]) denotes the extinction-corrected integrated flux of the [O~\textsc{i}]~$\lambda\lambda6300,6364$ doublet in units of ${\rm erg~s^{-1}~cm^{-2}}$, $D$ is the distance to the supernova in Mpc, and $T_4$ represents the temperature expressed in units of $10^4$~K. 

If the [O~\textsc{i}] emission is dominated by collisional excitation, the flux ratio of [O~\textsc{i}]~$\lambda6300$ to [O~\textsc{i}]~$\lambda5577$ can be used to constrain the temperature of the [O~\textsc{i}] emitting region \citep{1996ApJ...456..811H,2011AcA....61..179E}, and is given by the following expression:
\begin{equation}
\frac{F_{6300}}{F_{5577}}
= 0.03\beta_{6300}\times
\left[1 + 1.44T_3^{-0.034}
\left(\frac{10^8}{N_{\rm e}}\right)\right]
\exp\left(\frac{25.83}{T_3}\right).
\end{equation}
Here, $T_3$ is the temperature of the oxygen-emitting gas in units of $10^3$~K, $\beta_{6300}$ denotes the Sobolev escape probability ($\simeq1$) of the [O~\textsc{i}]~$\lambda6300$ line and is usually taken to be close to unity, and $N_{\rm e}$ is the electron density. 

The main difficulty of this method is that a prominent [O~\textsc{i}]~$\lambda5577$ emission feature is rarely detected in the late-time spectra of many SNe\,IIb \citep{2018MNRAS.476.3611G,2022MNRAS.513.5540M,2024ApJ...974..316D,2026A&A...706A.271Z}. 
When this line cannot be reliably measured, several studies have instead adopted $T_4=0.4$, following the treatment applied to SN\,1990I by \citet{2004A&A...426..963E}.

For SN\,2025ztn, the latest spectrum, obtained at 114~days after explosion, shows a distinct emission feature near the expected position of [O~\textsc{i}]~$\lambda5577$.
After subtracting a local pseudo-continuum, we integrated the [O~\textsc{i}]~$\lambda\lambda6300,6364$ feature from $-5000~{\rm km~s^{-1}}$ relative to $\lambda6300$ to $+5000~{\rm km~s^{-1}}$ relative to $\lambda6364$, corresponding to approximately 6195--6470~\AA, adopting the velocity bounds used by \citet{2023MNRAS.523..954V}.
Following the matched-velocity approach of \citet{2011AcA....61..179E}, we integrated the $\lambda5577$ Gaussian model over $\pm5000~{\rm km~s^{-1}}$ relative to its rest wavelength and treated its flux as an upper limit to the oxygen-line contribution.

For the temperature calculation, we assumed the optically thin ratio $F_{6300}/F_{6364}=3$, since the doublet components cannot be reliably separated \citep{li1992forbidden,taubenberger2009nebular}.
We adopted a representative electron-density range of $N_{\rm e}=(2$--$4)\times10^9~{\rm cm^{-3}}$, based on the late-time SE-SN estimates of \citet{2011AcA....61..179E}.
Therefore, we estimate a temperature of approximately 5600~K for the [O~\textsc{i}] emitting region. This result is comparable to the temperatures of approximately 4800--5600~K inferred for SN\,2017ivv at 110~days \citep{2020MNRAS.499..974G}.

The temperature estimate is subject to several systematic uncertainties. 
At 114~days, SN\,2025ztn may not yet have fully transitioned to the nebular phase, and line blending and radiative-transfer effects may affect the measured oxygen-line ratio. 
In particular, the feature near 5577~\AA\ may be affected by [Fe~\textsc{ii}]~$\lambda5528$, as also found for SN\,2018gk \citep{2021MNRAS.503.3472B}, which would overestimate the [O~\textsc{i}]~$\lambda5577$ flux and bias the inferred temperature toward higher values.
Since the oxygen mass inferred from Equation~(\ref{eq11}) increases toward lower temperatures, the value of approximately $0.53~M_\odot$ obtained using the representative high-density temperature limit should be regarded as a model-dependent lower limit.

\subsection{The progenitor of SN\,2025ztn}

The progenitor mass is one of the key parameters for understanding the formation mechanism of SNe\,IIb. 
It not only determines the pre-explosion stellar structure and nucleosynthetic yields, but is also closely related to the degree of hydrogen-envelope stripping, the explosion energy, and the subsequent photometric and spectroscopic evolution. 
\citet{1996ApJ...460..408T} performed detailed explosive nucleosynthesis calculations for massive stars and predicted the oxygen yields for progenitors of different initial masses. 
For progenitor masses of 13, 15, 20, and 25 $M_\odot$, the corresponding oxygen masses were found to be 0.22, 0.43, 1.48, and 3.0 $M_\odot$, respectively. 
Based on the oxygen mass estimated for SN\,2025ztn, we infer an initial zero-age main-sequence (ZAMS) mass of \(M_{\rm ZAMS} \gtrsim 15~M_\odot\), although this estimate should be regarded as a lower limit because the oxygen-mass measurement itself is a lower limit.

Oxygen is primarily synthesised during the hydrostatic burning stages of stellar evolution, and the ejected oxygen mass therefore depends strongly on the progenitor's initial mass. 
In contrast, calcium is produced mainly in the explosive silicon-burning region and is much less sensitive to the progenitor mass. Consequently, the flux ratio between [O~\textsc{i}]~$\lambda\lambda6300,6364$ and [Ca~\textsc{ii}]~$\lambda\lambda7291,7324$ has been proposed as a useful diagnostic of progenitor mass \citep{1987ApJ...322L..15F,1989ApJ...343..323F,2026ApJ..1001..156W}.
For SN\,2025ztn, we measure an [O~\textsc{i}]/[Ca~\textsc{ii}] flux ratio of approximately 1.17 in the spectrum obtained at 114~days after explosion. Comparison with the SN\,IIb model sequence discussed by \citet{2023ApJ...949...93F} suggests an intermediate-mass progenitor, broadly consistent with the He15--He18 models and an initial mass of approximately 15--18~$M_\odot$.
The progenitor-mass range inferred from the [O~\textsc{i}]/[Ca~\textsc{ii}] ratio is consistent with the lower constraint of $M_{\rm ZAMS}\gtrsim15~M_\odot$ inferred above by comparing the oxygen-mass lower limit with the nucleosynthetic yields of \citet{1996ApJ...460..408T}.

Based on the above discussion, we conclude that SN\,2025ztn most likely originated from a progenitor with an initial ZAMS mass of approximately $M_{\rm ZAMS}\approx15$--$18~M_\odot$. 
Such a progenitor likely experienced substantial envelope stripping prior to explosion, consistent with the binary-evolution scenario commonly invoked for SNe\,IIb.

\section{Conclusion}
\label{conclusion}

We have presented optical photometric and spectroscopic observations of SN\,2025ztn, a SN\,IIb in UGCA~023. The explosion epoch is constrained to be $\rm {MJD}=60959.19\pm0.14$ from the last non-detection and first detection. 
Our data trace the photometric evolution from the first few days to about 120~days after explosion, and the spectroscopic evolution from +1.0 to +114.3~days, covering the transition from the early photospheric phase to the onset of the nebular phase.

SN\,2025ztn shows a rapid blue-band evolution, with a $g$-band rise time of 14.72~days and redder-band rise times of approximately 19--21~days. 
No prominent optical shock-cooling peak is detected in the available early data, suggesting that any cooling component was weak, short-lived, or mainly emitted at shorter wavelengths. 
The optical pseudo-bolometric light curve reaches a peak luminosity of $L_{\rm peak}=(1.67\pm0.19)\times10^{42}~{\rm erg~s^{-1}}$. An Arnett-like model gives $M_{\rm Ni}=0.14\pm0.01~M_\odot$, $M_{\rm ej}=1.4\pm0.3~M_\odot$, and $E_{\rm K}=(0.4\pm0.1)\times10^{51}$~erg, placing SN\,2025ztn among the relatively low-ejecta-mass and low-energy SNe\,IIb.

The spectra show the normal evolution of a SN\,IIb. H$\alpha$ and He~\textsc{i} are visible at early phases, followed by the strengthening of helium features and the gradual emergence of oxygen and calcium emission as the ejecta become optically thinner. 
The measured velocities follow the ordering $v_{\rm H\alpha}>v_{\rm He~I}>v_{\rm Fe~II}$, consistent with a stratified ejecta structure. 
The late-time [O~\textsc{i}] emission gives a lower limit on the oxygen mass of about $0.53~M_\odot$, and the [O~\textsc{i}]/[Ca~\textsc{ii}] flux ratio is approximately 1.17. Together with the low ejecta mass, these diagnostics favour a substantially stripped progenitor with an initial ZAMS mass of $M_{\rm ZAMS}\approx15$--$18~M_\odot$.

Overall, SN\,2025ztn is a rapidly evolving, low-ejecta-mass SN\,IIb, probably produced by a progenitor that retained only a limited hydrogen-rich envelope before explosion. 
Its properties are consistent with substantial envelope removal through binary interaction. 
Continued early high-cadence photometry, especially in the blue and ultraviolet bands, together with late-time spectroscopy, will be essential for clarifying the diversity of SN\,IIb progenitor radii, envelope masses, and internal ejecta structures.

\paragraph{Data availability}
The photometric data are presented in the Table~\ref{tab:photlog}.
The spectra presented in this paper are available through WISeREP at
\url{https://www.wiserep.org/object/29173}.

\begin{acknowledgements}

This study is supported by the National Natural Science Foundation of China (Nos 12225304, 12288102, 12473033, 12333008, 12090040/3), the CAS Project for Young Scientists in Basic Research (YSBR-148), the National Key R\&D Program of China No. 2021YFA1600403, the Yunnan Revitalization Talent Support Program (Yunling Scholar Project), the Yunnan Science and Technology Program (Nos 202501AS070005, 202605AS350010, 202601BC070011 and 202305AB350003), the Yunnan Fundamental Research Project (No. 202201BC070003, 202401BC070007), and the International Centre of Supernovae (ICESUN), Yunnan Key Laboratory of Supernova Research (No. 202505AV340004). 

We acknowledge the support of the staff of the LJT.
Funding for the LJT has been provided by the CAS and the People’s Government of Yunnan Province. 
The LJT is jointly operated and administrated by YNAO and Center for Astronomical Mega-Science, CAS.

\end{acknowledgements}

\bibliographystyle{bibtex/aa}
\bibliography{bibtex/cite}
\onecolumn

\begin{appendix}
\clearpage
\section{Supplementary figures}
\label{appendix A}
\begin{figure*}
    \sidecaption   
    \includegraphics[width=10cm]{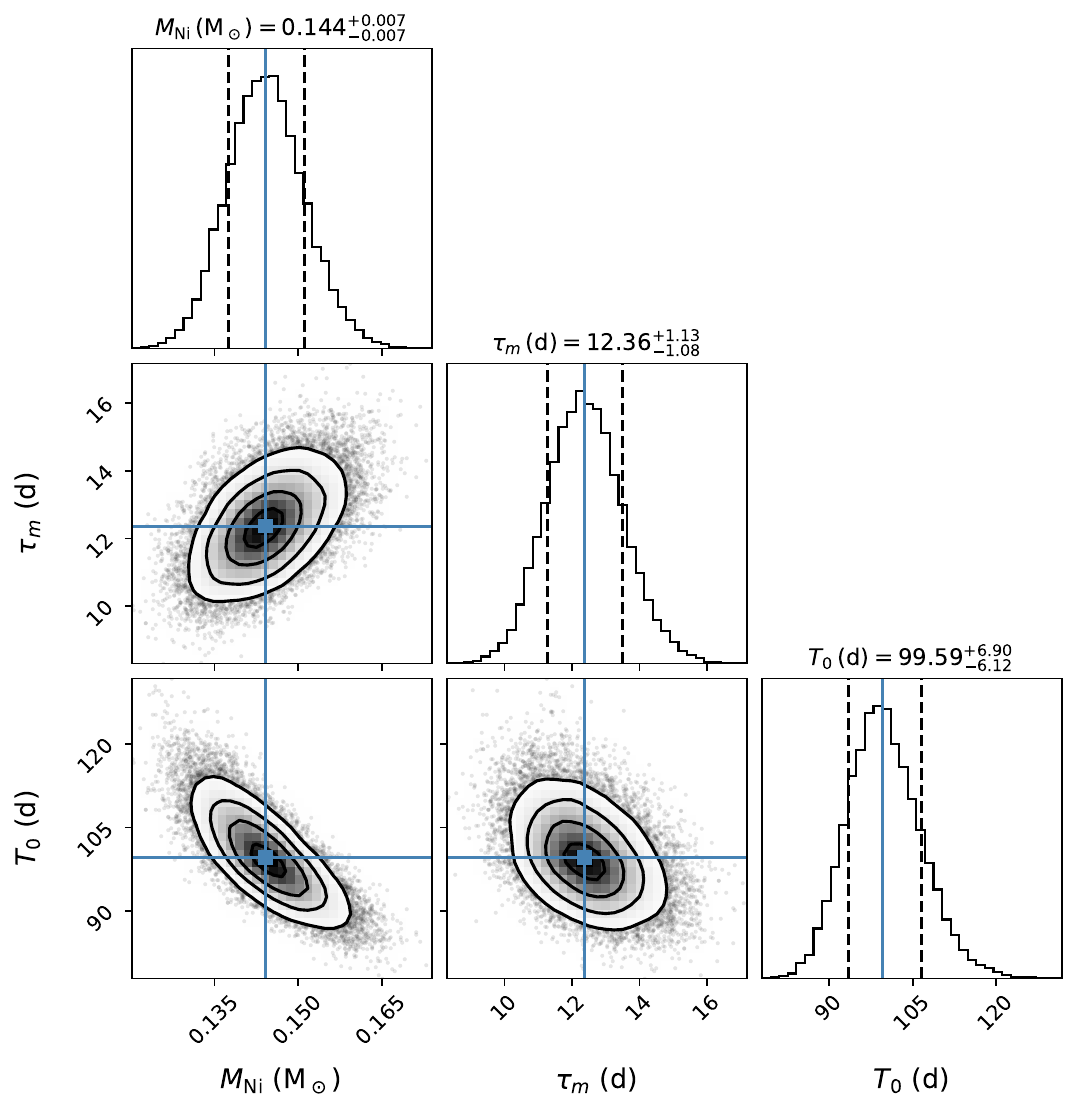}
    \caption{Posterior distributions of the Arnett-like model parameters for SN\,2025ztn. The fitted parameters are $M_{\rm Ni}$, $\tau_m$, and $T_0$. The blue lines indicate the median values, while the dashed lines mark the 1$\sigma$ uncertainties.
}
    \label{fig:corner}
\end{figure*}

\begin{figure*}
    \sidecaption    
    \includegraphics[width=10cm]{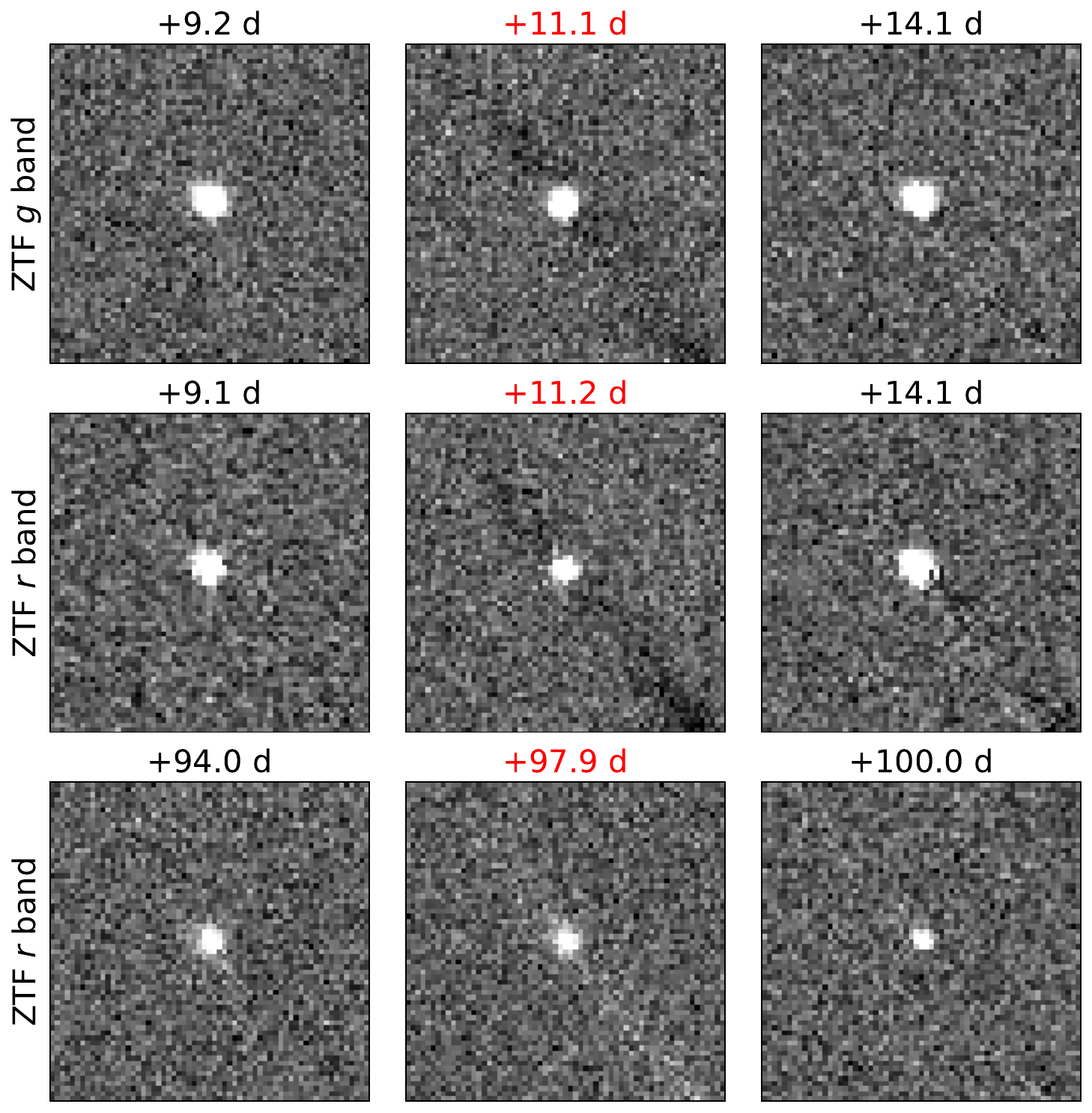}
    \caption{ZTF difference-image cutouts centred on SN\,2025ztn at three consecutive epochs. The upper and middle rows show the rising-phase observations in the $g$ and $r$ bands, respectively, while the bottom row shows the late-time $r$-band observations. The anomalous measurements are shown in the central column and labelled in red.}
    \label{fig:anomalous}
\end{figure*}

\clearpage
\section{Data tables}
\label{appendix B}
\begin{table}
\caption{Photometric observations log of SN\,2025ztn obtained with LJT.}
\label{tab:photlog}
\centering
\renewcommand{\arraystretch}{1.3}
\begin{tabular*}{\textwidth}{@{\extracolsep{\fill}}ccccccccccc}
\hline\hline
MJD & $u$ & $\sigma_u$ & $g$ & $\sigma_g$ & $r$ & $\sigma_r$ & $i$ & $\sigma_i$ & $z$ & $\sigma_z$ \\
\hline
60969.6 & 17.608 & 0.155 & 16.787 & 0.013 & 16.502 & 0.032 & 16.657 & 0.073 & 16.789 & 0.104 \\
60974.7 & 17.814 & 0.015 & 16.577 & 0.045 & 16.192 & 0.019 & 16.210 & 0.016 & 16.415 & 0.024 \\
60975.7 & 17.911 & 0.029 & 16.566 & 0.028 & 16.147 & 0.018 & 16.156 & 0.020 & 16.290 & 0.022 \\
60977.7 & $\cdots$ & $\cdots$ & 16.614 & 0.034 & 16.115 & 0.020 & 16.140 & 0.025 & 16.305 & 0.030 \\
60987.5 & $\cdots$ & $\cdots$ & 17.307 & 0.034 & 16.412 & 0.006 & 16.249 & 0.020 & 16.392 & 0.028 \\
60988.5 & 19.506 & 0.048 & 17.296 & 0.023 & 16.425 & 0.016 & 16.281 & 0.021 & 16.453 & 0.032 \\
60989.5 & 19.721 & 0.053 & 17.472 & 0.027 & 16.501 & 0.021 & 16.312 & 0.020 & 16.441 & 0.035 \\
60992.5 & $\cdots$ & $\cdots$ & 17.488 & 0.045 & 16.625 & 0.035 & 16.418 & 0.026 & $\cdots$ & $\cdots$ \\
60996.6 & 20.224 & 0.061 & 17.845 & 0.026 & 16.835 & 0.026 & 16.564 & 0.030 & 16.646 & 0.038 \\
60999.6 & 20.343 & 0.047 & 18.058 & 0.031 & 16.877 & 0.014 & 16.646 & 0.028 & 16.680 & 0.037 \\
61007.5 & $\cdots$ & $\cdots$ & 18.335 & 0.026 & 17.263 & 0.018 & 16.978 & 0.017 & $\cdots$ & $\cdots$ \\
61013.6 & $\cdots$ & $\cdots$ & 18.309 & 0.038 & 17.428 & 0.023 & 17.179 & 0.018 & $\cdots$ & $\cdots$ \\
61019.5 & 20.469 & 0.056 & 18.493 & 0.040 & 17.452 & 0.022 & 17.215 & 0.017 & 16.978 & 0.095 \\
61029.6 & $\cdots$ & $\cdots$ & 18.609 & 0.025 & 17.720 & 0.026 & 17.477 & 0.020 & 17.245 & 0.020 \\
61050.6 & $\cdots$ & $\cdots$ & 18.819 & 0.032 & 18.048 & 0.029 & 17.991 & 0.023 & 17.394 & 0.022 \\
61053.5 & $\cdots$ & $\cdots$ & 18.854 & 0.035 & 18.109 & 0.017 & 18.006 & 0.025 & $\cdots$ & $\cdots$ \\
61060.6 & $\cdots$ & $\cdots$ & 18.902 & 0.038 & 18.246 & 0.020 & 18.179 & 0.030 & $\cdots$ & $\cdots$ \\
61069.5 & $\cdots$ & $\cdots$ & $\cdots$ & $\cdots$ & 18.315 & 0.019 & 18.443 & 0.026 & $\cdots$ & $\cdots$ \\
\hline
\end{tabular*}
\end{table}

\begin{table}
\caption{Spectroscopic observation log of SN\,2025ztn obtained with LJT.}
\label{tab:speclog}
\centering
\renewcommand{\arraystretch}{1.3}
\begin{tabular*}{\textwidth}{@{\extracolsep{\fill}}cccccc}
\hline\hline
Date & MJD & Phase$^{a}$ & Telescope$+$Instrument & Grism/Grating$+$Slit & Exp. time \\
     &     & (days)      &                         &                       & (s) \\
\hline
2025/10/26 & 60974.75 & $+15.6$  & LJT$+$YFOSC      & Grism3$+$2.51$^{\prime\prime}$  & 1800 \\
2025/10/29 & 60977.73 & $+18.5$  & LJT$+$YFOSC      & Grism3$+$2.51$^{\prime\prime}$  & 2000 \\
2025/11/08 & 60987.60 & $+28.4$  & LJT$+$YFOSC      & Grism3$+$2.51$^{\prime\prime}$  & 2000 \\
2025/11/09 & 60988.58 & $+29.4$  & LJT$+$YFOSC      & Grism3$+$2.51$^{\prime\prime}$  & 2000 \\
2025/11/10 & 60989.61 & $+30.4$  & LJT$+$YFOSC      & Grism3$+$2.51$^{\prime\prime}$  & 700  \\
2025/11/13 & 60992.53 & $+33.3$  & LJT$+$YFOSC      & Grism3$+$2.51$^{\prime\prime}$  & 700  \\
2025/11/17 & 60996.60 & $+37.4$  & LJT$+$YFOSC      & Grism3$+$2.51$^{\prime\prime}$  & 700  \\
2025/12/04 & 61013.61 & $+54.4$  & LJT$+$YFOSC      & Grism3$+$2.51$^{\prime\prime}$  & 2000 \\
2025/12/20 & 61029.63 & $+70.4$  & LJT$+$YFOSC      & Grism3$+$2.51$^{\prime\prime}$  & 2400 \\
2025/12/29 & 61038.62 & $+79.4$  & LJT$+$YFOSC      & Grism3$+$2.51$^{\prime\prime}$  & 2600 \\
2026/01/13 & 61053.55 & $+94.3$  & LJT$+$YFOSC      & Grism3$+$2.51$^{\prime\prime}$  & 3300 \\
2026/02/02 & 61073.53 & $+114.3$ & LJT$+$YFOSC      & Grism3$+$2.51$^{\prime\prime}$  & 3200 \\
\hline
\end{tabular*}
\tablefoot{
$^{a}$ Phases are measured relative to the adopted explosion epoch of MJD~60959.19.
}
\end{table}

\begin{table}[htbp]
\caption{Reference stars in the field of SN\,2025ztn.}
\label{tab:refstars}
\centering
\renewcommand{\arraystretch}{1.3}
\begin{tabular}{cccccccc}
\hline\hline
Number & R.A. & Decl. & $u$ & $g$ & $r$ & $i$ & $z$ \\
\hline
1  & 02:03:16.21 & $-09$:40:48.78 & 16.339(0.006) & 15.189(0.003) & 14.721(0.003) & 14.491(0.004) & 14.402(0.004) \\
2  & 02:03:16.50 & $-09$:36:55.71 & 21.254(0.132) & 18.726(0.008) & 17.353(0.005) & 16.692(0.005) & 16.331(0.008) \\
3  & 02:03:13.98 & $-09$:35:58.34 & 18.154(0.015) & 17.252(0.005) & 16.981(0.005) & 16.888(0.005) & 16.885(0.010) \\
4  & 02:03:12.74 & $-09$:37:49.05 & 19.073(0.027) & 17.818(0.006) & 17.294(0.005) & 17.124(0.006) & 17.101(0.012) \\
5  & 02:03:07.46 & $-09$:41:13.73 & 19.901(0.040) & 17.329(0.005) & 16.042(0.004) & 15.437(0.004) & 15.090(0.005) \\
6  & 02:03:00.29 & $-09$:40:41.34 & 17.534(0.010) & 16.108(0.003) & 15.607(0.004) & 15.413(0.004) & 15.337(0.005) \\
7  & 02:02:59.79 & $-09$:40:34.98 & 17.506(0.009) & 16.492(0.004) & 16.180(0.004) & 16.046(0.004) & 16.017(0.007) \\
8  & 02:02:50.17 & $-09$:42:57.25 & 16.646(0.006) & 15.084(0.003) & 14.515(0.003) & 14.276(0.004) & 14.185(0.004) \\
9  & 02:02:50.00 & $-09$:38:39.71 & 17.470(0.011) & 16.053(0.003) & 15.554(0.003) & 15.385(0.004) & 15.356(0.005) \\
10 & 02:02:47.40 & $-09$:37:52.92 & 20.042(0.051) & 17.366(0.005) & 15.957(0.004) & 15.245(0.003) & 14.848(0.004) \\
\hline
\end{tabular}
\tablefoot{
The magnitudes are taken from the SDSS Data Release catalogue in the $ugriz$ bands.
}
\end{table}

\begin{table}[htbp]
\caption{Adopted parameters for constructing the absolute $r$-band light curves of SN\,2025ztn and the comparison SNe\,IIb.}
\label{tab:comparison_sne}
\centering
\renewcommand{\arraystretch}{1.3}
\begin{tabular*}{\textwidth}
{@{\extracolsep{\fill}}lccccc}
\hline\hline
SN &
Explosion epoch &
Redshift &
Distance modulus &
$E(B-V)_{\rm tot}$ &
References \\
&
(MJD) &
$z$ &
(mag) &
(mag) &
\\
\hline
SN\,1993J
& 49072.0
& $-0.000113$
& $27.80 \pm 0.08$
& $0.19 \pm 0.09$
& 1,2,3\\

SN\,2008ax
& 54528.3
& $0.001931$
& $29.92 \pm 0.29$
& $0.30 \pm 0.10$
& 4,5 \\

SN\,2011dh
& 55712.5
& $0.001638$
& $29.46 \pm 0.28$
& $0.070 \pm 0.055$
& 6,7 \\

SN\,2011fu
& 55824.0
& $0.01845$
& $34.36 \pm 0.15$
& $0.100 \pm 0.040$
& 8 \\

SN\,2013df
& 56449.5
& $0.00239$
& $31.65 \pm 0.30$
& $0.098 \pm 0.016$
& 9 \\

SN\,2016gkg
& 57651.2
& $0.00490$
& $32.11 \pm 0.38$
& $0.107 \pm 0.045$
& 10,11 \\

SN\,2020acat
& 59192.0
& $0.007932$
& $32.74 \pm 0.27$
& $0.0207 \pm 0.0004$
& 12 \\

SN\,2022crv
& 59626.7
& $0.008091$
& $32.50 \pm 0.40$
& $0.210 \pm 0.016$
& 13,14 \\

SN\,2025ztn
& 60959.19
& $0.0123$
& $33.71 \pm 0.15$
& $0.108 \pm 0.016$
& This work \\
\hline
\end{tabular*}

\tablefoot{References: 1. \cite{1994AJ....107.1022R}; 2. \cite{freedman1994hubble}; 3. \cite{richardson2006absolute}; 4. \cite{2008MNRAS.389..955P}; 5. \cite{taubenberger2011he}; 6. \cite{2013MNRAS.433....2S}; 7. \cite{2015A&A...580A.142E}; 8. \cite{2015MNRAS.454...95M}; 9. \cite{2014MNRAS.445.1647M}; 10. \cite{2017ApJ...837L...2A}; 11. \cite{2018Natur.554..497B}; 12. \cite{2022MNRAS.513.5540M}; 13. \cite{2023ApJ...957..100G}; 14. \cite{2024ApJ...974..316D}.
}
\end{table}

\end{appendix}
\end{document}